\documentclass[american,aps, prb, reprint, superscriptaddress, longbibliography]{revtex4-2}
\usepackage[T1]{fontenc}
\usepackage[utf8]{inputenc}
\usepackage{xcolor}
\usepackage{babel}
\usepackage{amsmath}
\usepackage{amssymb}
\usepackage{graphicx}
\usepackage{multirow}
\usepackage[normalem]{ulem}
\usepackage[pdfusetitle,
 bookmarks=true,bookmarksnumbered=false,bookmarksopen=false,
 breaklinks=false,pdfborder={0 0 1},backref=false,colorlinks=true]
 {hyperref}
\hypersetup{
 linkcolor=blue, citecolor=blue, urlcolor=blue}

\makeatletter
\usepackage{comment}
\usepackage{placeins}
\makeatother

\begin{document}
\title{{Symplectic Hatano-Nelson quasicrystal: $PT$ symmetry-breaking, localization, and entanglement phase transitions}}
\author{Shenlin Wu}
\affiliation{College of Physics and Optoelectronic Engineering, Ocean University
of China, Qingdao, China 266100}
\author{Longwen Zhou}
\email{zhoulw13@u.nus.edu}
\affiliation{College of Physics and Optoelectronic Engineering, Ocean University
of China, Qingdao, China 266100}
\affiliation{Key Laboratory of Optics and Optoelectronics, Qingdao, China 266100}
\affiliation{Engineering Research Center of Advanced Marine Physical Instruments
and Equipment of MOE, Qingdao, China 266100}
\begin{abstract}
The Hatano-Nelson (HN) model and its symplectic extension serve as paradigms for exploring point-gap topology, non-Hermitian skin effects, and entanglement phase transitions. In this work, we introduce a quasiperiodic symplectic HN model and reveal its rich phases and transitions that originate from the interplay among nonreciprocity, disorder, and spin-orbit coupling. We identify all phase boundaries analytically and elucidate the physical properties of the system by examining its spectrum, state profiles, and entanglement entropy from a unified perspective. Under periodic boundary conditions, the system exhibits parity and time-reversal ($PT$) symmetry-breaking under weak disorder and undergoes Anderson localization at different disorder strengths in the $PT$-invariant and $PT$-broken regions. These transitions are accompanied by entanglement phase transitions from volume-law and log-law to area-law scalings. Meanwhile, complex spectra emerge when the nonreciprocity exceeds a threshold, regardless of whether the underlying phase is extended or localized. Under open boundary conditions, we identify an area-law-to-area-law entanglement transition due to the interplay between skin- and Anderson-dominated localization. Further studies of the entanglement entropy along phase boundaries reveal sub-volume scaling laws jointly determined by critical-state profiles and boundary conditions. Our work thus establishes the symplectic HN quasicrystal as a unique platform for exploring $PT$, localization, and entanglement transitions with competing mechanisms, thus enriching the physics of non-Hermitian disordered systems.
\end{abstract}
\maketitle

\section{Introduction}\label{sec:Introduction}

Non-Hermitian physics offers a powerful framework for describing open and dissipative quantum systems \cite{Moiseyev2011,Heiss2012,Daley2014,ElGanainy2018,Gong2018,McDonald2018,Miri2019,Lieu2019,Ashida2020,Matsumoto2020,Bergholtz2021,Zhou2021,Okuma2023,Zhou2023Entropy}, where gain and loss, nonreciprocal couplings, and measurement backaction can fundamentally alter spectral and transport properties. Among the many intriguing phenomena, $PT$ symmetry \cite{Bender1998,Makris2008,Guo2009,Rueter2010,Peng2014} and non-Hermitian skin effects (NHSEs) \cite{Lee2016,Yao2018,Yokomizo2019,Okuma2020,Zhang2020} have attracted particular attention. The HN model \cite{Hatano1996} occupies a paradigmatic position in this context. It features asymmetric hoppings and exhibits the accumulation of bulk eigenstates at one boundary under open boundary conditions (OBCs). This extreme boundary sensitivity, known as NHSEs, invalidates the standard Bloch-band picture and calls for refined theoretical descriptions. The symplectic generalization of the HN (SHN) model \cite{Okuma2020,Kawabata2020,Kawabata2023} further incorporates spin-selective nonreciprocity and spin-orbit coupling. It exhibits ${\mathbb Z_2}$ bidirectional skin effects, transitions between extended and skin-localized phases, and $PT$ symmetry-breaking, thus providing a minimal platform in which non-Hermitian topology, spin structures, and spectral transitions are intertwined.

Quasiperiodic disorder offers a controllable route to Anderson localization \cite{Anderson1958,Lee1985,Kramer1993,Wiersma1997,Schwartz2007,Billy2008,Roati2008,Evers2008,Abrahams2010,Segev2013}. The Aubry-Andr\'e-Harper (AAH) model \cite{Aubry1980} as a prototype exhibits a self-dual localization transition between extended and localized phases. When non-Hermitian effects and disorder coexist, their competition can generate rich phases that are absent in either Hermitian or clean non-Hermitian systems \cite{Zeng2017,Jiang2019,Longhi2019,Longhi2019a,Hamazaki2019,Liu2020,Liu2020b,Zeng2020,Zhai2020,Cai2021,Liu2021,Liu2021a,Longhi2021,Tang2021,Claes2021,Weidemann2022,Han2022,Lin2022,Zhou2022,Qian2024,Kokkinakis2024,Du2025}. For example, the interplay between nonreciprocity and quasiperiodicity results in two competing localization mechanisms \cite{Jiang2019, Longhi2019, Zeng2020, Claes2021, Lin2022, Du2025}. While non-Hermitian skin localization pushes states toward boundaries, disorder tends to localize them in the bulk. Their interplay can generate distinct localization behaviors, but the resulting spectral and entanglement phenomena remain largely unexplored, especially in symplectic non-Hermitian systems.

Entanglement represents a unique diagnostic for non-Hermitian quantum matter \cite{Amico2008,Li2018,Chan2019,Li2019,Cao2019,Skinner2019,Bao2020,Choi2020,Gullans2020,Chen2020,Buchhold2021,Lavasani2021,Gopalakrishnan2021,Noel2022,Zhang2022,Koh2023,Google2023,Fisher2023,Kells2023,Lee2024a}. In nonunitary dynamics, the steady-state entanglement entropy (EE) \cite{Vidal2003,Calabrese2004,Calabrese2005,Peschel2009,Herviou2019,Panda2020,Mu2020} can display scaling laws that reflect the underlying spectral and localization properties. For clean or disordered non-Hermitian systems, volume-law, log-law, and area-law scalings of the EE were identified \cite{Srednicki1993,Holzhey1994,Calabrese2009,Eisert2010,Chang2020,Okuma2021,Feng2023}, and entanglement phase transitions have been shown to accompany localization transitions \cite{Alberton2021,Bacsi2021,Chen2022,Turkeshi2022,Kawabata2023,LeGal2023,Zhou2023a,Granet2023,Turkeshi2024,Zhou2024b,Zhou2024,Li2024,Zhou2024Floquet,Li2023}. However, much less is known about the combined effects of symplectic nonreciprocity, quasiperiodic disorder, and boundary conditions on entanglement characteristics. In particular, it is not clear whether competitions between skin and Anderson localization can lead to entanglement transitions with unique anomalous critical scalings.

Motivated by these questions, we investigate an SHN quasicrystal (SHNQC), which consists of the SHN chain subjected to an onsite quasiperiodic potential. Because the similarity transformation that block-diagonalizes the SHN model acts locally within each unit cell and commutes with the onsite potential, the SHNQC can be mapped onto two nonreciprocal AAH chains. This mapping allows us to determine all phase boundaries analytically and uncover the rich interplay among nonreciprocity, disorder, and spin-orbit interaction. Under periodic boundary conditions (PBCs), we identify a $PT$-breaking transition under weak disorder when the nonreciprocity increases. In the $PT$-invariant and $PT$-broken regions, strong disorder separately drives Anderson localization at two distinct critical strengths. These localization transitions are accompanied by different entanglement transitions: the steady-state EE crosses from volume-law to area-law scaling in the $PT$-invariant regime, and from log-law to area-law scaling in the $PT$-broken regime. Under OBCs, the interplay between skin- and Anderson-dominated localization produces a localization-to-localization transition. The associated entanglement transition is of the area-law-to-area-law type. Moreover, steady-state EE exhibits sub-volume critical scaling laws along different phase boundaries due to the self-similar Fibonacci ladder structures in state profiles and the symmetric multifractal states of two self-dual chains. These results lead to a unified phase diagram for the SHNQC.

The rest of the paper is organized as follows. In Sec.~\ref{sec:SHNM}, we recap the SHN model with a focus on its symmetry and spectral aspects. In Sec.~\ref{sec:SHNQC}, we introduce the SHNQC and present our main results. Section \ref{subsec:PTT} discusses the spectrum and $PT$ transitions. Section \ref{subsec:ALT} addresses localization transitions and NHSEs. Section \ref{subsec:EPT} investigates the entanglement phase transitions. Section \ref{subsec:crit} examines the entanglement scalings and state profiles at criticality. Section \ref{subsec:GPD} sketches a general phase diagram that integrates the spectral, localization, and entanglement properties. We summarize and discuss our findings in Sec.~\ref{sec:Conclusion}. Additional calculation details are collected in the Appendices \ref{subsec:AppA}--\ref{subsec:AppE}.

\section{Symplectic Hatano-Nelson model\label{sec:SHNM}}

\begin{figure}
\begin{centering}
\includegraphics[scale=0.49]{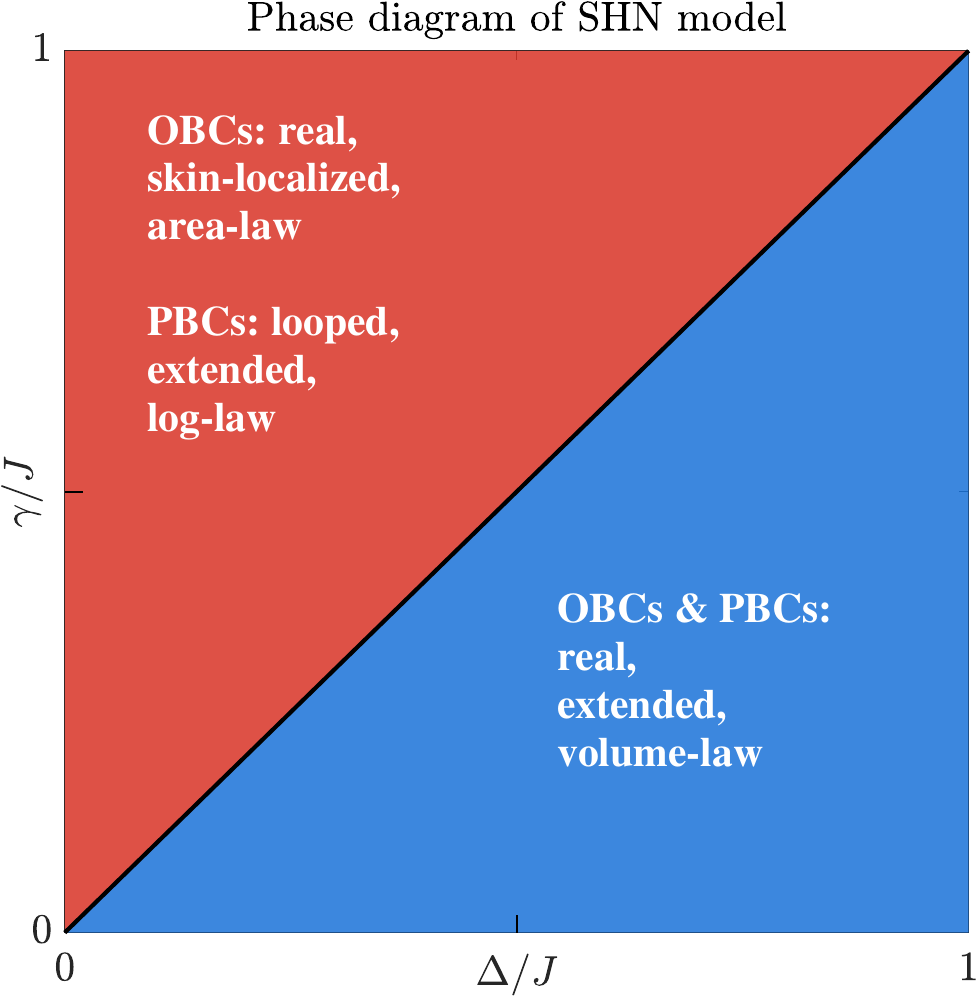}
\par\end{centering}
\caption{{Phase diagram of the SHN model. When $|\gamma|<|\Delta|$, the spectrum
is real, all the bulk eigenstates are extended, and the steady-state
EE follows the volume-law under both PBCs and OBCs. When $|\gamma|>|\Delta|$,
the spectrum is real (looped), all the bulk eigenstates are skin-localized
(extended), and the steady-state EE follows the area-law (log-law)
under OBCs (PBCs). Across the phase boundary $|\gamma|=|\Delta|$,
a $PT$ transition occurs with the change of spectral topology under
PBCs, a skin-localization transition arises with the change of eigenstate
profiles under OBCs, and entanglement phase transitions occur under
both PBCs and OBCs \cite{Kawabata2020,Kawabata2023}.} \label{fig:PD0}}
\end{figure}

This section briefly recaps the physics of the SHN model, addressing its symmetries and spectral features. The Hamiltonian of the SHN model \cite{Kawabata2020} takes the form
\begin{alignat}{1}
H= & \sum_{n}{\bf c}_{n}^{\dagger}\frac{J\sigma_{0}}{2}{\bf c}_{n+1}+{\rm H.c.}
+ \sum_{n}{\bf c}_{n}^{\dagger}\frac{i\gamma\sigma_{z}+\Delta\sigma_{x}}{2i}{\bf c}_{n+1}\nonumber \\
- & \sum_{n}{\bf c}_{n+1}^{\dagger}\frac{i\gamma\sigma_{z}+\Delta\sigma_{x}}{2i}{\bf c}_{n}.\label{eq:H}
\end{alignat}
Here, $\sigma_{0}$ is the two by two identity matrix, and $\sigma_{x,y,z}$
are Pauli matrices in their usual representations. The two-component
operator ${\bf c}_{n}^{\dagger}\equiv(c_{n,\uparrow}^{\dagger},c_{n,\downarrow}^{\dagger})$,
where $c_{n,\uparrow}^{\dagger}$ and $c_{n,\downarrow}^{\dagger}$
are the creation operators of a fermion with spin up and down in the $n$th
unit cell, respectively. The parameters $J$, $\gamma$ and $\Delta$
are all real-valued. The term $J\sigma_{0}$ introduces a uniform
hopping for particles in each spin species. The term $i\gamma\sigma_{z}$
generates a spin-dependent nonreciprocity, making the hopping amplitudes
of spin up and down particles asymmetric when $\gamma\neq0$ and thus
controlling the non-Hermitian effects. Finally, the term $\Delta\sigma_{x}$
introduces a spin-orbit coupling that leads to the spin-flip of a
particle after each hopping step.

Under PBCs, the Hamiltonian of the SHN model can be expressed in momentum
space as $H=\sum_{k}{\bf c}_{k}^{\dagger}H(k){\bf c}_{k}$, which
is obtained via the Fourier transformation ${\bf c}_{n}^{\dagger}=\frac{1}{\sqrt{N}}\sum_{k}e^{-ikn}{\bf c}_{k}^{\dagger}$.
Here, $N$ denotes the total number of unit cells, $k\in[-\pi,\pi)$
is the quasimomentum, and ${\bf c}_{k}^{\dagger}\equiv(c_{k,\uparrow}^{\dagger},c_{k,\downarrow}^{\dagger})$.
The Bloch Hamiltonian $H(k)$ of the SHN model reads
\begin{equation}
H(k)=J\cos k\sigma_{0}+(i\gamma\sigma_{z}+\Delta\sigma_{x})\sin k.\label{eq:Hk}
\end{equation}
It can be verified that $H(k)$ has the symplectic (${\cal S}$),
time-reversal (${\cal T}$) and parity (${\cal P}$) symmetries, given
by
\begin{alignat}{1}
{\cal S}=\sigma_{y}: & \qquad{\cal S}H^{\top}(k){\cal S}^{-1}=H(-k),\label{eq:S}\\
{\cal T}=\sigma_{z}: & \qquad{\cal T}H^{*}(k){\cal T}^{-1}=H(-k),\label{eq:T}\\
{\cal P}=\sigma_{y}: & \qquad{\cal P}H(k){\cal P}^{-1}=H(-k).\label{eq:P}
\end{alignat}
The $PT$ symmetry of $H(k)$ further allows its spectrum to be real
in certain parameter regions. In fact, $H(k)$ has two bands
with dispersion relations
\begin{equation}
E_{\pm}(k)=J\cos k\pm i\sqrt{\gamma^{2}-\Delta^{2}}\sin k,\label{eq:Ek}
\end{equation}
and we would obtain two real (complex-conjugated) Bloch bands whenever
$|\gamma|\leq|\Delta|$ ($|\gamma|>|\Delta|$).

The SHN model could exhibit reciprocal NHSEs under OBCs \cite{Kawabata2023}. To see this,
we can perform a similarity transformation ${\cal V}$ on $H(k)$.
The transformed Hamiltonian is given by
\begin{alignat}{1}
{\cal H}(k)& = {\cal V}^{-1}H(k){\cal V}\nonumber \\
& = J\cos k\sigma_{0}+i\sqrt{\gamma^{2}-\Delta^{2}}\sin k\sigma_{z}.\label{eq:calHk}
\end{alignat}
Explicitly, the transformation matrices ${\cal V}^{-1}$ and ${\cal V}$
are given by the left and right eigenvectors of the coefficient matrix
$i\gamma\sigma_{z}+\Delta\sigma_{x}$. They are $k$-independent and
act between internal degrees of freedom (see Appendix \ref{subsec:AppA}
for details). Introducing the shorthand notation
\begin{equation}
J_{\pm}\equiv\frac{J\pm\sqrt{\gamma^{2}-\Delta^{2}}}{2},\label{eq:Jpm}
\end{equation}
we can express the transformed Hamiltonian ${\cal H}(k)$ in the block-diagonalized
form
\begin{equation}
{\cal H}(k)=\begin{pmatrix}J_{+}e^{ik}+J_{-}e^{-ik} & 0\\
0 & J_{-}e^{ik}+J_{+}e^{-ik}
\end{pmatrix}.\label{eq:HSk2}
\end{equation}
It is clear that the two diagonal elements of ${\cal H}(k)$ represent
two decoupled HN chains. NHSEs could then arise for both $\uparrow$
and $\downarrow$ spin species with opposite skin-localization directions
once $|J_{+}|\neq|J_{-}|$, or equivalently $|\gamma|>|\Delta|$.
Under OBCs, when $|J_{+}|>|J_{-}|$ ($|J_{+}|<|J_{-}|$), the spin
up and down components of each bulk state tend to be skin-localized
at the left and right (right and left) edges of the lattice, respectively.

The condition for reciprocal NHSEs to arise in the SHN model can
also be deduced from its generalized Brillouin zone (GBZ) \cite{Kawabata2020}. Treating
the scalar Hamiltonians $J_{\pm}e^{ik}+J_{\mp}e^{-ik}$ along the
diagonal of ${\cal H}(k)$ as two standard HN chains separately, we
can find their GBZ, whose radii are given by
\begin{equation}
|\beta_{\pm}|=\sqrt{\left|\frac{J_{\mp}}{J_{\pm}}\right|}=\sqrt{\left|\frac{J\mp\sqrt{\gamma^{2}-\Delta^{2}}}{J\pm\sqrt{\gamma^{2}-\Delta^{2}}}\right|}.\label{eq:GBZpm}
\end{equation}
When $|\gamma|<|\Delta|$, we have $|\beta_{\pm}|=1$, and the GBZ
reduces to the standard BZ (a unit circle on the complex $\beta$
plane), leading to the absence of NHSEs under OBCs. When $|\gamma|>|\Delta|$,
we find $|\beta|\neq1$ for any nonzero $J$, and the hopping terms
$J_{\pm}$ become nonreciprocal for both $\uparrow$ and $\downarrow$
spin species, producing reciprocal and bidirectional NHSEs. At $|\gamma|=|\Delta|$,
a transition occurs between the absence and presence of NHSEs, which
coincides with the $PT$-transition in the Bloch bands of $H(k)$.
To capture these transitions, a $\mathbb{Z}_{2}$ topological
invariant was introduced, which is nontrivial (trivial) in the $PT$-broken
($PT$-invariant) phase with (without) NHSEs. Therefore, reciprocal
NHSEs in the SHN model can also be referred to as $\mathbb{Z}_{2}$ NHSEs. A phase diagram of the SHN model is summarized in Fig.~\ref{fig:PD0}.

In the next section, we will uncover that with spatial quasiperiodicity,
the phases in SHN model can be greatly enriched due to the
active interplay among spin-orbit coupling, spin-selective nonreciprocity,
and correlated disorder. Notably, entanglement transitions among volume-law,
log-law, and area-law phases could jointly emerge, and sub-volume scaling laws in the steady-state EE arise at the intersections phases with different localization nature.

\section{Symplectic Hatano-Nelson quasicrystal\label{sec:SHNQC}}

This section presents our main results about SHNQC. We first
introduce our model and deduce its phase boundaries, which
further allow us to infer the possible phases and transitions that
could arise under both PBCs and OBCs. In Secs.~\ref{subsec:PTT},
\ref{subsec:ALT}, and \ref{subsec:EPT}, we numerically demonstrate
the appearance of $PT$, localization, and entanglement transitions in
the SHNQC, which separate phases of distinct spectral, transport, and
entanglement features. A detailed analysis further reveals the emergence of
sub-volume scaling laws in steady-state EE along critical lines and their underlying physical mechanisms in Sec.~\ref{subsec:crit}. Finally, an overall phase diagram for the SHNQC is given in Sec.~\ref{subsec:GPD} by integrating its $PT$ spectral transition, skin localization, Anderson localization, and the associated entanglement characteristics into a unified scheme.

We start by introducing our model of SHNQC, whose lattice Hamiltonian reads
\begin{equation}
H'=H+\sum_{n}{\bf c}_{n}^{\dagger}[V\cos(2\pi\eta n)\sigma_{0}]{\bf c}_{n},\label{eq:Hp}
\end{equation}
where $H$ is given by Eq. (\ref{eq:H}). $V\in\mathbb{R}$ controls
the strength of the quasiperiodic potential, which is applied equally
to the spin up and down species in each unit cell $n$. To introduce
quasiperiodicity, we take the parameter $\eta$ to be an irrational
number, and let $\eta=(\sqrt{5}-1)/2$ in our numerical calculations.
Importantly, the similarity transformations ${\cal V}^{-1}$ and ${\cal V}$
in Eq.~(\ref{eq:calHk}), which are given by $\mathsf{V}^{-1}=\sum_{n}{\bf c}_{n}^{\dagger}{\cal V}^{-1}{\bf c}_{n}$
and $\mathsf{V}=\sum_{n}{\bf c}_{n}^{\dagger}{\cal V}{\bf c}_{n}$
in real space, do not affect the onsite potential of $H'$. This
is because the intercell hopping terms are invariant under the action
of a local identity ${\bf c}_{n}^{\dagger}{\bf c}_{n}$, while both
the ${\cal V}^{-1}$ and ${\cal V}$ acting between spin up and down
components within each unit cell commute with $\sigma_{0}$. Therefore,
the transformations $\mathsf{V}^{-1}$ and $\mathsf{V}$ can be applied
to block diagonalize $H'$, yielding 
\begin{equation}
{\cal H}'=\mathsf{V}^{-1}H'\mathsf{V}=\begin{bmatrix}{\cal H}'_{\uparrow} & \mathbb{O}_{N}\\
\mathbb{O}_{N} & {\cal H}'_{\downarrow}
\end{bmatrix}.\label{eq:calHp}
\end{equation}
Here, $\mathbb{O}_{N}$ is an $N\times N$ zero matrix. The diagonal blocks are given by
\begin{alignat}{1}
{\cal H}'_{\uparrow}= & \sum_{n}\left(J_{+}c_{n,\uparrow}^{\dagger}c_{n+1,\uparrow}+J_{-}c_{n+1,\uparrow}^{\dagger}c_{n,\uparrow}\right)\nonumber \\
+ & \sum_{n}V\cos(2\pi\eta n)c_{n,\uparrow}^{\dagger}c_{n,\uparrow},\label{eq:calHpA}\\
{\cal H}'_{\downarrow}= & \sum_{n}\left(J_{-}c_{n,\downarrow}^{\dagger}c_{n+1,\downarrow}+J_{+}c_{n+1,\downarrow}^{\dagger}c_{n,\downarrow}\right)\nonumber \\
+ & \sum_{n}V\cos(2\pi\eta n)c_{n,\downarrow}^{\dagger}c_{n,\downarrow}.\label{eq:calHpB}
\end{alignat}
We notice that the Hamiltonians ${\cal H}'_{\uparrow}$ and ${\cal H}'_{\downarrow}$
describe two spin-polarized chains, having separately the spin up
and down components of the original SHNQC. When $|\gamma|<|\Delta|$,
we find $J_{+}=J_{-}^{*}$ according to Eq.~(\ref{eq:Jpm}), and the
Hamiltonians ${\cal H}'_{\uparrow}$ and ${\cal H}'_{\downarrow}$
are both Hermitian, each describing an AAH model with hopping amplitudes
$|J_{\pm}|=\sqrt{J^{2}+\Delta^{2}-\gamma^{2}}/2$. In this parameter
regime, the total Hamiltonian ${\cal H}'$ is $PT$-invariant with real
spectra. With an increase in disorder strength, a localization transition
would occur, after which all bulk states of ${\cal H}'$
change from extended to localized. The critical point of this Anderson
transition is given by the self-duality point $|V|=2|J_{\pm}|$ of the AAH model, or explicitly
\begin{equation}
|V|=\sqrt{J^{2}+\Delta^{2}-\gamma^{2}}\qquad{\rm for}\qquad|\gamma|<|\Delta|.\label{eq:PB1}
\end{equation}
This is the first phase boundary of the SHNQC, which arises under
both PBCs and OBCs and separates an extended phase from a localized
phase. It further dictates an entanglement phase transition, as the
EE of steady states are expected to show volume-law and area-law scalings
vs the system size in the extended and localized phases, respectively.
Meanwhile, the spectral topology of ${\cal H}'$ remains intact across
this phase boundary due to its $PT$-invariance in the domain of associated
parameters.

When $|\gamma|>|\Delta|$, we find $|J_{+}|\neq|J_{-}|$ according
to Eq.~(\ref{eq:Jpm}) for any $J\neq0$. In this case, the nearest-neighbor
couplings in ${\cal H}'_{\uparrow}$ and ${\cal H}'_{\downarrow}$
become asymmetric with opposite nonreciprocity, leading to reciprocal
and bidirectional NHSEs in ${\cal H}'$ under OBCs. Meanwhile,
the enhancement of quasiperiodic potential would generate a
phase transition, after which extended (skin-localized) eigenstates
become Anderson-localized in the bulk under PBCs (OBCs). The critical
point of this transition appears at $|V|=2\max(|J_{+}|,|J_{-}|)$,
or explicitly
\begin{equation}
|V|=\begin{cases}
|J+\sqrt{\gamma^{2}-\Delta^{2}}| & J>0,\,|\gamma|>|\Delta|,\\
|J-\sqrt{\gamma^{2}-\Delta^{2}}| & J<0,\,|\gamma|>|\Delta|.
\end{cases}\label{eq:PB2}
\end{equation}
This is the second phase boundary we identified. Despite the localization
transition, one may also expect an entanglement transition to occur
with the increase of $|V|$, through which
the EE of steady states change from log-law (area-law) to area-law
scalings vs the system size under PBCs (OBCs). Note in passing that
the area-law phases in the regions with $|V|<2\max(|J_{+}|,|J_{-}|)$
and $|V|>2\max(|J_{+}|,|J_{-}|)$ have different physical origins
under OBCs. The former occurs due to NHSEs-induced boundary localization,
while the latter is rooted in disorder-induced bulk localization. Across
the phase boundary, skin modes must delocalize from the boundary and
relocalize into the bulk, yielding a unique phase along
the critical line with sub-volume entanglement scalings, as will be further clarified in Secs.~\ref{subsec:EPT} and \ref{subsec:crit}.

When $|\gamma|>|\Delta|$, the $PT$ symmetry is also broken in the regime
with $|V|<2\max(|J_{+}|,|J_{-}|)$ due to the spin-selective hopping
asymmetry. In this region, the spectra of ${\cal H}'_{\uparrow}$
and ${\cal H}'_{\downarrow}$ form loops on the complex
plane, with winding numbers $\pm1$ around the origin. The
spectral topology changes when $|V|$ goes beyond the phase boundary
$2\max(|J_{+}|,|J_{-}|)$, after which the eigenenergies of ${\cal H}'_{\uparrow}$
and ${\cal H}'_{\downarrow}$ both tend to accumulate along the
Re$E$ axis. Their spectral winding numbers then vanish.
Interestingly, the SHNQC possesses another spectral phase boundary
due to non-Hermitian effects.
Applying an additional similarity transformation to ${\cal H}'$
in Eq.~(\ref{eq:calHp}), we can symmetrize its hopping
amplitudes, producing left-to-right and right-to-left hoppings of equal
magnitudes $J_{{\rm s}}=\sqrt{J_{+}J_{-}}=\sqrt{J^{2}+\Delta^{2}-\gamma^{2}}/2$.
When $|\gamma|>\sqrt{J^{2}+\Delta^{2}}$, the symmetrized hopping
$J_{{\rm s}}$ becomes purely imaginary, and complex eigenvalues would
inevitably arise in the spectrum of ${\cal H}'$ under both PBCs and
OBCs, even in its Anderson localized phase. We thus identify a third
phase boundary of the spectral transition, namely
\begin{equation}
|\gamma|=\sqrt{J^{2}+\Delta^{2}},\label{eq:PB3}
\end{equation}
which arises when $|\gamma|>|\Delta|$.
Note in passing that this $PT$ transition does not
accompany any changes in the spectral topology, i.e., no complex spectral
loops will develop further when $|\gamma|>\sqrt{J^{2}+\Delta^{2}}$, which is in stark contrast to the $PT$ transitions
that are usually expected in spinless HN quasicrystals.

Finally, the condition $|\gamma|=|\Delta|$ introduces a fourth phase
boundary, which is formally inherited from the clean SHN model. A
$PT$-breaking transition occurs across this critical line
from $|\gamma|<|\Delta|$ to $|\gamma|>|\Delta|$. However, this phase
boundary could not extend throughout the parameter space of the system
(i.e., persistent at any $J$ and $V$) due to the quasiperiodic disorder.
In fact, it ends at $|V|=|J|$, so that the fourth phase boundary
of SHNQC reads
\begin{equation}
|\gamma|=|\Delta|\qquad{\rm for}\qquad|V|<|J|.\label{eq:PB4}
\end{equation}
The constraint of this phase boundary is found by noting from 
Eq.~(\ref{eq:Jpm}) that when $|\gamma|=|\Delta|$, we have $J_{+}=J_{-}=J/2$.
The ${\cal H}'_{\uparrow}$ and ${\cal H}'_{\downarrow}$ in 
Eqs.~(\ref{eq:calHpA}) and (\ref{eq:calHpB}) then reduce to standard
AAH models, with the self-duality point at $|V|=|J|$. When $|V|$
goes beyond this critical point, the disorder is strong enough to
Anderson-localize all the eigenstates of the system and pin their energies
to the Re$E$ axis. Therefore, the rise of $|\gamma|$ from below to above
$|\Delta|$ around $|\gamma|=|\Delta|$ would not induce
a $PT$-transition when $|V|>|J|$. This observation makes another obvious
distinction between the phase diagrams of clean and quasiperiodic
SHN models.

 {In summary, we have analytically deduced four phase boundaries for
the SHNQC, as given by Eqs.~(\ref{eq:PB1})--(\ref{eq:PB4}).
These phase boundaries, together with detailed numerical results about
the spectrum, localization, and entanglement properties, allow us to
establish the general phase diagram of our system, as will be discussed
in the following subsections. To focus on the interplay between disorder
and non-Hermitian effects, we will set the system parameters $J=\Delta=1$
throughout our numerical calculations. We also focus on the parameter
regime with non-negative $V$ and $\gamma$. Under these parameter
choices, the explicit expressions of four phase boundaries in 
Eqs.~(\ref{eq:PB1})--(\ref{eq:PB4}) are summarized in Table \ref{tab:PB}.}

\begin{table}
\caption{Phase boundaries of the SHNQC and their line styles in relevant
figures of this section. The explicit expressions of phase boundaries
are obtained after fixing the system parameters $J=\Delta=1$ and
assuming $V,\gamma\protect\geq0$ in Eqs.~(\ref{eq:PB1})--(\ref{eq:PB4}).
\label{tab:PB}}
\centering{}%
\begin{tabular}{|c|c|c|}
\hline 
\textbf{Line style} & \textbf{Phase boundary} & \textbf{Condition}\tabularnewline
\hline 
\hline 
Solid & $\gamma=1$ & $V\in[0,1]$\tabularnewline
\hline 
Dashed-dotted & $\gamma=\sqrt{2}$ & $V\in[0,\infty)$\tabularnewline
\hline 
Dotted & $\gamma=\sqrt{2-V^{2}}$ & $V\in[1,\sqrt{2}]$\tabularnewline
\hline 
Dashed & $\gamma=\sqrt{(V-1)^{2}+1}$ & $V\in[1,\infty)$\tabularnewline
\hline 
\end{tabular}
\end{table}

\subsection{Spectrum and $PT$ transitions\label{subsec:PTT}}

We first consider the spectral aspects of SHNQC, which can be obtained
by solving the eigenvalue equation $H'|\psi\rangle=E|\psi\rangle$
for its lattice Hamiltonian $H'$ in Eq.~(\ref{eq:Hp}). To unveil
the spectrum transitions, we introduce the following
two quantities
\begin{alignat}{1}
|{\rm Im}E|_{\max} & \equiv\max_{j\in\{1,...,L\}}|{\rm Im}E_{j}|,\label{eq:EImin}\\
|{\rm Im}E|_{{\rm ratio}} & \equiv L_{{\rm Im}}/L.\label{eq:EIratio}
\end{alignat}
Here, $L$ is the total number of eigenenergies of $H'$, and $E_{j}$
denotes the $j$th eigenvalue of $H'$. $L_{{\rm Im}}$ counts the
number of eigenenergies whose imaginary parts are nonzero. The quantity
$|{\rm Im}E|_{\max}$ picks the largest imaginary part of the energy
in the spectrum of $H'$. Therefore, it locates the boundary of $PT$-breaking
transitions, through which $|{\rm Im}E|_{\max}$ changes from zero
to a finite value. Meanwhile, $|{\rm Im}E|_{{\rm ratio}}$ quantifies
the ratio of complex eigenvalues in the spectrum. Therefore,
it tells us whether the spectrum becomes fully or only partially complex
after the $PT$ transition. Together, these two quantities offer an overall
description for the spectrum of SHNQC.

\begin{figure}
\begin{centering}
\includegraphics[scale=0.48]{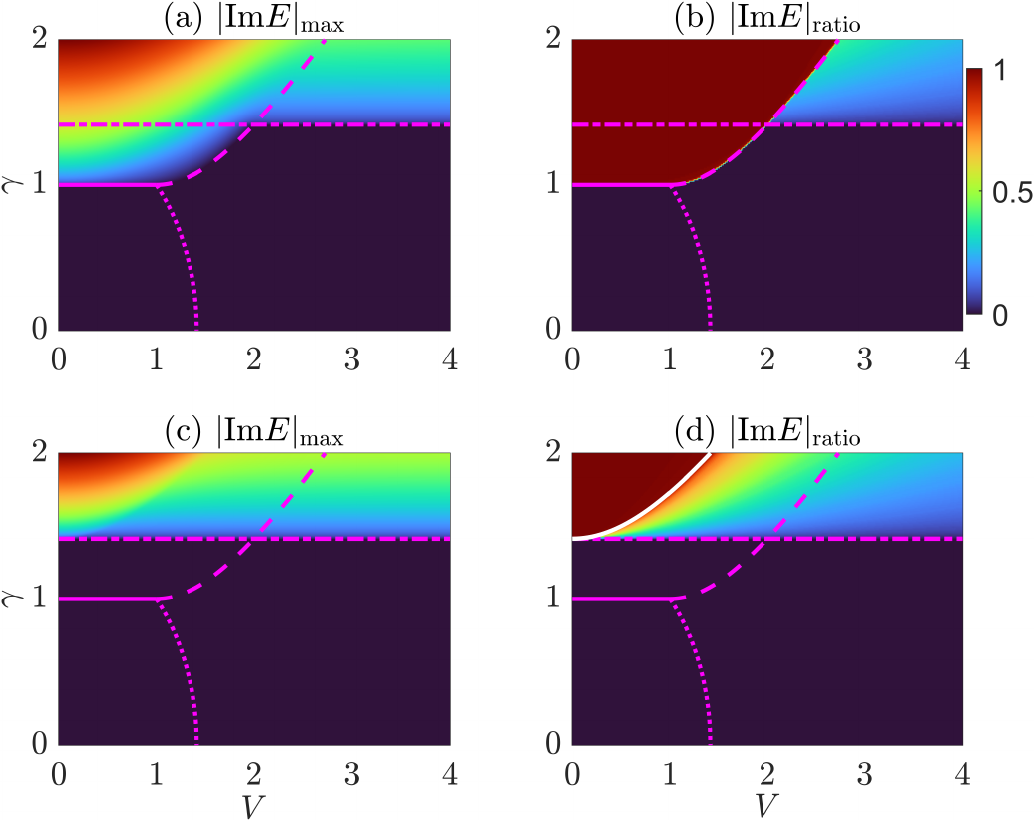}
\par\end{centering}
\caption{ {The maximum of imaginary parts of energies and the ratio of complex
eigenenergies, $|{\rm Im}E|_{\max}$ and $|{\rm Im}E|_{{\rm ratio}}$,
of SHNQC vs the quasiperiodic potential $V$ and hopping
asymmetry $\gamma$. Other system parameters are $J=\Delta=1$, $\eta=\left(\sqrt{5}-1\right)/2$,
and the total number of degrees of freedom is $L=1220$. The results
obtained under PBCs and OBCs are shown in panels (a), (b) and (c),
(d), respectively. All panels share the same color bar. The magenta
solid, dashed, dotted, and dashed-dotted lines represent the four
phase boundaries listed in Table \ref{tab:PB}. The white solid line
denotes a transition existing only under OBCs.}\label{fig:EvsVGAM}}
\end{figure}

\begin{figure*}
\begin{centering}
\includegraphics[scale=1]{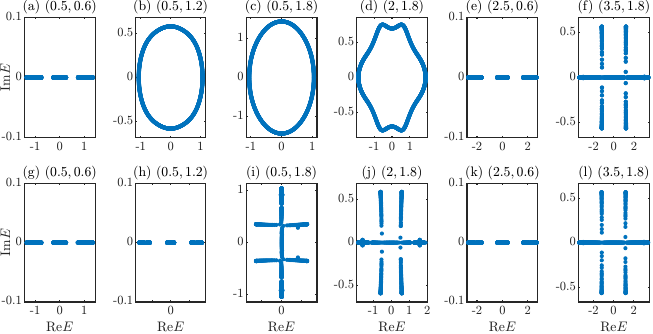}
\par\end{centering}
\caption{Spectra of the SHNQC under PBCs {[}in panels (a)--(f){]} and OBCs
{[}in panels (g)--(l){]}. The values of system parameters $(V,\gamma)$
are shown in the caption of each panel. Other system parameters are
$J=\Delta=1$, $\eta=\left(\sqrt{5}-1\right)/2$, and the total
number of degrees of freedom is $L=1220$.\label{fig:EPBCOBC}}
\end{figure*}

Under PBCs, the $|{\rm Im}E|_{\max}$ and $|{\rm Im}E|_{{\rm ratio}}$
of SHNQC are shown in Figs.~\ref{fig:EvsVGAM}(a) and \ref{fig:EvsVGAM}(b),
respectively, with the phase boundaries of Table \ref{tab:PB} highlighted
therein. Below the critical boundary $\gamma=1$,
no signatures of spectral transitions are observed in both Figs.~\ref{fig:EvsVGAM}(a)
and \ref{fig:EvsVGAM}(b), which imply that this is a $PT$-unbroken
regime for all bulk states. In between the critical lines $\gamma=1$
for $V\in[0,1]$ and $\gamma=\sqrt{2}$, we identify a complex-to-real
spectral transition with the increase of the quasiperiodic potential strength
$V$, which happens along the phase boundary $\gamma=\sqrt{(V-1)^{2}+1}$.
As will be discussed later, this transition also accompanies a disorder-driven
Anderson transition, through which all the bulk states of SHNQC become
localized with their eigenenergies pinned along the real axis, and
the $PT$ symmetry is recovered. Above the critical line $\gamma=\sqrt{2}$,
we find no transition signatures across the curve $\gamma=\sqrt{(V-1)^{2}+1}$
in $|{\rm Im}E|_{\max}$, which implies that the maximum of imaginary
parts in the bulk spectrum changes smoothly nearby, and the $PT$ symmetry
remains broken on both sides of this phase boundary. Meanwhile, a
marked difference is observed in the spectrum composition above $\gamma=\sqrt{2}$
when the critical line $\gamma=\sqrt{(V-1)^{2}+1}$ is crossed,
where the bulk spectrum changes from purely complex with $|{\rm Im}E|_{{\rm ratio}}\simeq1$
to partially complex with $|{\rm Im}E|_{{\rm ratio}}\in(0,1)$. Interestingly,
we find $|{\rm Im}E|_{{\rm ratio}}>0$ even in regions with strong
quasiperiodic disorder $V$. Therefore, the $PT$ symmetry is broken
in both the extended ($V\ll J$) and the localized ($V\gg J$) phases
of SHNQC whenever $\gamma>\sqrt{J^{2}+\Delta^{2}}$ (here, $J=\Delta=1$
and $\gamma>\sqrt{2}$). The underlying reason is that when the hopping
asymmetry $\gamma$ is strong enough, the hopping amplitudes would
become purely imaginary even after symmetrization {[}see Eq.~(\ref{eq:sfHp}){]}.
In this case, the $PT$ symmetry becomes explicitly
broken, and certain bulk states would carry complex energies even
if they have been Anderson localized. The observed transitions of
spectral composition in Fig.~\ref{fig:EvsVGAM}(b), as a result of
the interplay between symplectic symmetry and quasiperiodic disorder,
represents a unique spectral transition that does not accompany $PT$ transitions in SHNQC.

Under OBCs, we notice from Figs.~\ref{fig:EvsVGAM}(c) and \ref{fig:EvsVGAM}(d)
that the critical lines $\gamma=1$, $\gamma=\sqrt{2-V^{2}}$ and
$\gamma=\sqrt{(V-1)^{2}+1}$ are all irrelevant for the description
of spectral transitions. This can be understood by applying a similarity
transformation to the Hamiltonian $H'$ (see Appendix \ref{subsec:AppC}
for details), after which the hopping amplitudes become symmetrized
and remain Hermitian as long as $|\gamma|<\sqrt{J^{2}+\Delta^{2}}$
(here $\gamma<\sqrt{2}$), leading to a real spectrum. Above the critical
line $\gamma=\sqrt{2}$, the spectrum is a mixture of real and complex
eigenvalues, and the NHSEs dominate before the disorder becomes strong
enough. In particular, when $|\gamma|>\sqrt{J^{2}+\Delta^{2}+V^{2}}$ (here
$V<\sqrt{\gamma^{2}-2}$), the energies of all bulk states are complex
(see Appendix \ref{subsec:AppC} for details). In this regime,
the imaginary hoppings are too strong in comparison to the quasiperiodic
disorder, so that the latter could not pin bulk states to the
real-energy axis. Returning to the original representation of $H'$,
these complex-energy eigenmodes are reciprocal non-Hermitian skin
modes localized at both ends of the lattice, as will be revealed later.
When $|\gamma|<\sqrt{J^{2}+\Delta^{2}+V^{2}}$ (here $V>\sqrt{\gamma^{2}-2}$)
and $V<J+\sqrt{\gamma^{2}-\Delta^{2}}$ (here $V<1+\sqrt{\gamma^{2}-1}$),
the disorder is strong enough to lock a finite number of eigenmodes
along the real-energy axis, even though these modes are still skin-localized.
When $V>J+\sqrt{\gamma^{2}-\Delta^{2}}$, the disorder is so strong
that all non-Hermitian skin modes finally become Anderson-localized
in the bulk. However, the imaginary hoppings still enforce certain
bulk-localized modes to have complex energies in this regime, which
is different from the cases one usually expects in standard HN
quasicrystals, where all Anderson-localized bulk states have real
energies \cite{Jiang2019}. Further localization properties of the SHNQC
will be elaborated on in the next subsection.

For completeness, we collect the typical spectra of SHNQC on the complex
plane in Fig.~\ref{fig:EPBCOBC}.
We find that in the parameter regions satisfying 
\begin{equation}
\gamma<\begin{cases}
1 & V\in[0,1)\\
\sqrt{(V-1)^{2}+1} & V\in[1,2)\\
\sqrt{2} & V\in[2,\infty)
\end{cases}\label{eq:PTinv}
\end{equation}
in Fig.~\ref{fig:EvsVGAM}, the spectrum of the system is real under
both PBCs and OBCs, as illustrated in Figs.~\ref{fig:EPBCOBC}(a),
\ref{fig:EPBCOBC}(e), \ref{fig:EPBCOBC}(g) and \ref{fig:EPBCOBC}(k).
This is the $PT$-unbroken regime of the system. In parameter regions satisfying 
\begin{equation}
\gamma\in\begin{cases}
\left[1,\sqrt{2}\right) & V\in[0,1)\\
\left[\sqrt{(V-1)^{2}+1},\sqrt{2}\right) & V\in[1,2)
\end{cases}\label{eq:PTbrk1}
\end{equation}
in Fig.~\ref{fig:EvsVGAM}, the spectrum is real under OBCs but forms
a complex loop around $E=0$ under PBCs, as shown in Figs.~\ref{fig:EPBCOBC}(h)
and \ref{fig:EPBCOBC}(b), respectively. The former is located inside
the latter. This is the regime in which the $PT$ symmetry
is broken under PBCs while NHSEs emerge under OBCs. In the parameter
region satisfying 
\begin{equation}
\gamma>\sqrt{2+V^{2}}\label{eq:PTbrk2}
\end{equation}
in Fig.~\ref{fig:EvsVGAM}, the spectrum also forms a loop around
$E=0$ under PBCs, as shown in Fig.~\ref{fig:EPBCOBC}(c). Meanwhile,
the spectrum under OBCs is purely complex even in the presence of
NHSEs, as shown in Fig.~\ref{fig:EPBCOBC}(i). This is the regime where
the $PT$ symmetry is broken under both PBCs and OBCs, with the
latter due to large imaginary hopping parameters in the symmetrized
basis (see Appendix \ref{subsec:AppC} for details). In the parameter
region satisfying 
\begin{equation}
\sqrt{2}<\gamma<\sqrt{(V-1)^{2}+1}\quad{\rm for}\quad V\in[2,\infty)\label{eq:PTbrk3}
\end{equation}
in Fig.~\ref{fig:EvsVGAM}, the spectra are complex, while forming
no loops on the complex plane, as shown in Figs.~\ref{fig:EPBCOBC}(f)
and \ref{fig:EPBCOBC}(l). This is the regime where NHSEs vanish due
to strong quasiperiodic disorder under OBCs, yet complex eigenenergies
remain in the spectra due to strong imaginary hoppings. Finally, in
the parameter region with 
\begin{equation}
\sqrt{\gamma^{2}-2}<V<1+\sqrt{\gamma^{2}-1}\quad{\rm for}\quad\gamma\in\left[\sqrt{2},\infty\right)\label{eq:PTbrk4}
\end{equation}
in Fig.~\ref{fig:EvsVGAM}, the spectra are complex under both PBCs
and OBCs, with the former taking the shape of deformed loops around
$E=0$ as shown in Fig.~\ref{fig:EPBCOBC}(d). This is the regime
in which NHSEs still dominate, as indicated by the looped bulk spectrum
under PBCs. Nevertheless, the quasiperiodic disorder has become strong
enough to pin a considerable portion of the skin modes to the real-energy
axis under OBCs, as shown in Fig.~\ref{fig:EPBCOBC}(j).

In summary, compared to the clean SHN model or the typical HN
quasicrystal, the spectral patterns and the transitions among them
are markedly enriched by the interplay between spin-dependent nonreciprocity,
spin-orbit interaction, and quasiperiodic disorder in SHNQC. These
were demonstrated by our analytically predicted phase
boundaries and numerically identified spectral characteristics. The
localization and entanglement features of SHNQC will be further uncovered
and related to the spectral results in the following two subsections.

\subsection{Localization transitions and NHSEs}\label{subsec:ALT}

We next consider the localization aspects of SHNQC. Due to quasiperiodic
disorder, NHSEs, and their competitions, various types of localization-delocalization
transitions could occur. These transitions can be revealed by investigating
the inverse participation ratio (IPR). The IPR of a normalized right
eigenvector $|\psi_{j}\rangle$ ($j=1,...,L$) of $H'$ takes the
form
\begin{equation}
{\rm IPR}_{j}=\sum_{n=1}^{N}\sum_{\sigma=\uparrow,\downarrow}|\langle n,\sigma|\psi_{j}\rangle|^{4},\label{eq:IPR}
\end{equation}
where $|n,\sigma\rangle\equiv c_{n,\sigma}^{\dagger}|\emptyset\rangle$,
$|\emptyset\rangle$ is the vacuum state, and $N$ denotes the total
number of unit cells. For a spatially extended and exponentially
localized eigenstate $|\psi_{j}\rangle$, ${\rm IPR}_{j}$ takes
a finite value and approaches zero as $1/L$ in the limit $L=2N\rightarrow\infty$,
respectively. Using ${\rm IPR}_{j}$, we can define the minimal
and average IPR as
\begin{alignat}{1}
{\rm IPR}_{\min}= & \min_{j\in\{1,...,L\}}({\rm IPR}_{j}),\label{eq:IPRmin}\\
{\rm IPR}_{{\rm ave}}= & \frac{1}{L}\sum_{j=1}^{L}{\rm IPR}_{j}.\label{eq:IPRave}
\end{alignat}

\begin{figure}
\begin{centering}
\includegraphics[scale=0.47]{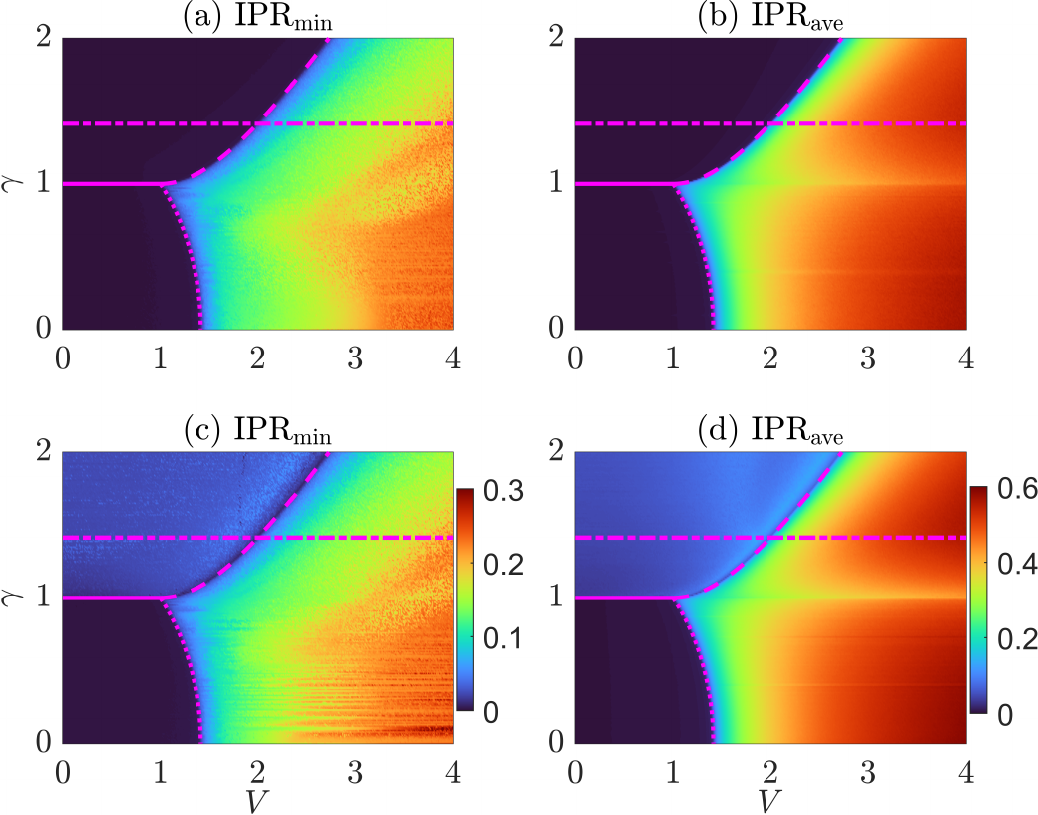}
\par\end{centering}
\caption{The minimal and average IPR
vs the onsite potential $V$ and hopping asymmetry $\gamma$. Other
system parameters are $J=\Delta=1$, $\eta=\left(\sqrt{5}-1\right)/2$,
and the total number of degrees of freedom is $L=1220$. The results
obtained under PBCs and OBCs are shown in panels (a), (b) and (c),
(d), respectively. Panels (a) and (c) {[}(b) and (d){]} share the
same color bar. The solid, dashed, dotted, and dashed-dotted lines
denote the four phase boundaries listed in Table \ref{tab:PB}.\label{fig:IPRvsVGAM}}
\end{figure}

When the first localized bulk state sets in due to disorder
or NHSEs, we will have ${\rm IPR}_{\min}>0$ in the limit $L\rightarrow\infty$,
highlighting the beginning of a localization transition. When
${\rm IPR}_{{\rm ave}}$ goes from zero to a finite value in the
limit $L\rightarrow\infty$, all the bulk eigenstates of $H'$ are
localized, so that the localization transition has finished. If
${\rm IPR}_{\min}$ and ${\rm IPR}_{{\rm ave}}$ change between zero
and finite values along the same phase boundary, the system would
possess only extended and localized bulk phases. On the other hand,
if the ${\rm IPR}_{\min}$ and ${\rm IPR}_{{\rm ave}}$ go from zero
to finite values along different phase boundaries, the system would
have critical or mobility edge phases, in which the bulk eigenstates show
multifractal patterns or have both extended and localized constituents.
In general, ${\rm IPR}_{\min}$ and ${\rm IPR}_{{\rm ave}}$ provide
sufficient means for us to distinguish phases of different localization
nature in SHNQC.

\begin{figure*}
\begin{centering}
\includegraphics[scale=1.2]{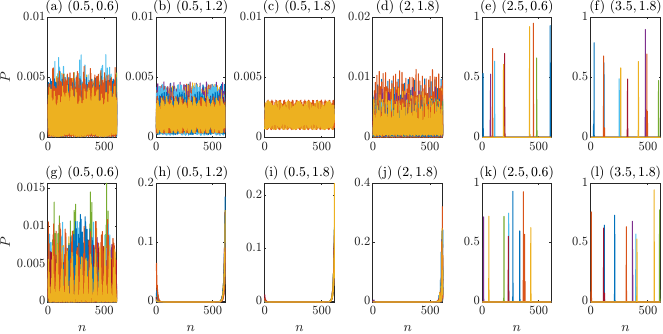}
\par\end{centering}
\caption{State profiles of the SHNQC under PBCs {[}in panels (a)--(f){]} and OBCs
{[}in panels (g)--(l){]}. The probability distributions $P$ of ten
randomly chosen bulk eigenstates of $H'$ are shown in each panel,
where $n$ denotes the unit cell index. The values of system parameters
$(V,\gamma)$ are shown in the caption of each panel. Other parameters
are $J=\Delta=1$, $\eta=\left(\sqrt{5}-1\right)/2$, and the total
number of unit cells is $N=610$.\label{fig:PPBCOBC}}
\end{figure*}

In Fig.~\ref{fig:IPRvsVGAM}, we present the ${\rm IPR}_{\min}$ and
${\rm IPR}_{{\rm ave}}$ under different boundary conditions vs
the potential strength $V$ and the hopping asymmetry $\gamma$ that
drive Anderson localization and NHSEs separately. Under PBCs, the results in
Figs.~\ref{fig:IPRvsVGAM}(a) and \ref{fig:IPRvsVGAM}(b) imply that
when $\gamma<1$ (i.e., the $PT$-invariant, skin-effect-free regime
of the clean SHN model), all the bulk states of SHNQC are extended
(Anderson-localized) if $V<\sqrt{2-\gamma^{2}}$ ($V>\sqrt{2-\gamma^{2}}$),
and a localization transition occurs along the phase
boundary in Eq.~(\ref{eq:PB1}) (here $V^{2}+\gamma^{2}=2$). When
$\gamma>1$ (i.e., the $PT$-broken, skin-effect-dominated regime of
the clean SHN model), all bulk states of SHNQC are extended (Anderson-localized)
if $V<\sqrt{\gamma^{2}-1}+1$ ($V>\sqrt{\gamma^{2}-1}+1$), and a
localization transition occurs along the phase boundary
in Eq.~(\ref{eq:PB2}) {[}here $(V-1)^{2}+1=\gamma^{2}${]}. All these
observations are in perfect agreement with our theoretical predictions.
The dependence of critical lines in Eqs.~(\ref{eq:PB1}) and (\ref{eq:PB2})
on both $V$ and $\gamma$ clearly demonstrates that the observed
localization transitions originate from the interaction
between disorder and non-Hermitian effects. Finally, when $\gamma=1$
(i.e., the $PT$-transition point of the clean SHN model), all bulk
states of SHNQC are extended (Anderson-localized) if $V<1$ ($V>1$),
and a localization transition occurs at $V=1$. These
facts can be explained by applying another similarity transformation
to $H'$ (see Appendix \ref{subsec:AppA} for details), after which
the effective hopping amplitudes $J_{\pm}=\left(J\pm\sqrt{\gamma^{2}-\Delta^{2}}\right)/2$
become $J_{\pm}=1$ at $\gamma=\Delta=1$, such that the system reduces
to two decoupled AAH models at their common self-duality point. The
critical line in Eq.~(\ref{eq:PB4}) can thus be understood by mapping
the SHNQC to AAH-type systems.

Under OBCs, we observe richer phases with different localization
properties due to the selective participation of NHSEs, as shown in 
Figs.~\ref{fig:IPRvsVGAM}(c) and \ref{fig:IPRvsVGAM}(d). Below the critical
line $\gamma=1$, we again find an extended phase and an Anderson-localized
phase on the left and right sides of the phase boundary in Eq.~(\ref{eq:PB1}),
respectively. They are separated by a localization
transition through which all bulk states become spatially extended
or localized simultaneously. This is expected as NHSEs are absent
in this regime. Above the critical line $\gamma=1$, we now have two
separate localized phases across the boundary in Eq.~(\ref{eq:PB2}),
which are produced by different physical mechanisms.
For $V<\sqrt{\gamma^{2}-1}+1$, NHSEs are strong enough to control
the bulk states, so that all bulk states are skin-localized
at both ends of the lattice, showing reciprocal skin localization
due to symplectic symmetry. For $V>\sqrt{\gamma^{2}-1}+1$, the
disorder is strong enough to dominate the bulk states,
so they all become Anderson-localized inside the bulk of the
lattice, showing no signatures of NHSEs. The critical line at $V=\sqrt{\gamma^{2}-1}+1$
thus describes a localization-to-localization transition between
a skin-localized phase and an Anderson-localized phase, which can
only be achieved by forming extended states inside the bulk region.
This latter point is clearly indicated by the notable drops of ${\rm IPR}_{\min}$
and ${\rm IPR}_{{\rm ave}}$ along the dashed lines in Figs.~\ref{fig:IPRvsVGAM}(c)
and \ref{fig:IPRvsVGAM}(d).

For completeness, we present the probability distributions of typical
bulk eigenstates of SHNQC under different boundary conditions in 
Fig.~\ref{fig:PPBCOBC}. In the region with
\begin{equation}
V<\sqrt{2-\gamma^{2}}\qquad{\rm for}\qquad\gamma<1,\label{eq:AL1}
\end{equation}
the bulk states are all extended under both PBCs and OBCs, as shown
in Figs.~\ref{fig:PPBCOBC}(a) and \ref{fig:PPBCOBC}(b). Since the
disorder and the hopping asymmetry are both relatively weak, Anderson
localization and NHSEs have not occurred in this regime. In regions
with 
\begin{equation}
V>\begin{cases}
\sqrt{2-\gamma^{2}} & \gamma\leq1\\
\sqrt{\gamma^{2}-1}+1 & \gamma>1
\end{cases},\label{eq:AL2}
\end{equation}
all bulk states are Anderson-localized inside the bulk under PBCs
and OBCs, as shown in Figs.~\ref{fig:PPBCOBC}(e), \ref{fig:PPBCOBC}(f)
and \ref{fig:PPBCOBC}(k), \ref{fig:PPBCOBC}(l), respectively. In
this regime, the disorder is too strong to suppress both hopping-facilitated
delocalization and hopping-asymmetry-induced NHSEs, leading to the
observed distributions. In the region with 
\begin{equation}
V<\sqrt{\gamma^{2}-1}+1\qquad{\rm for}\qquad\gamma>1,\label{eq:AL3}
\end{equation}
the bulk states are extended under PBCs while becoming skin-localized
under OBCs, as shown in Figs.~\ref{fig:PPBCOBC}(b)--\ref{fig:PPBCOBC}(d)
and Figs.~\ref{fig:PPBCOBC}(h)--\ref{fig:PPBCOBC}(j), respectively.
In this regime, asymmetric hoppings are strong enough, and NHSEs dominate
the bulk states, which are then enforced
to delocalize even in the presence of disorder under
PBCs, and are driven towards the edges under OBCs.

In summary, the probability distributions of the bulk states
in Fig.~\ref{fig:PPBCOBC} are consistent with the localization phase
diagram in Fig.~\ref{fig:IPRvsVGAM}. We conclude that the interplay
between quasiperiodic disorder and reciprocal NHSEs does indeed lead
to rich forms of phases with distinct localization nature, including
bulk extended phases, skin-localized phases, and Anderson-localized
phases, which could emerge within the same setup. Moreover, the competition
between disorder and nonreciprocity yields two types of localization
transition. The first, more conventional type occurs between
an extended phase and an Anderson-localized phase, with all bulk states
becoming extended or bulk-localized simultaneously across the phase
boundary. The second, less conventional type occurs between
a skin-localized and an Anderson-localized phase. This
localization-to-localization transition is mediated by the formation
of extended bulk states at criticality, through which the localization
center of the eigenstates could shift between edge and bulk regions.

With the established spectrum and localization features, we expect
rich types of scaling laws and entanglement transitions to arise in
the steady-state EE of SHNQC, as will be revealed in the next
subsection.

\begin{table*}
\caption{Scaling laws of the bipartite EE of steady states vs the
system size under PBCs and OBCs. In the first and fourth columns,
``Real'', ``Looped'', ``Mixed'', and ``Complex'' refer to four possible
compositions of the energy spectrum. In the first row, ``Extended'',
``Skin-localized'', and ``Anderson-localized'' refer to three possible
distributions of bulk states. \label{tab:EE}}
\centering{}%
\centering{}%
\begin{tabular}{|c|c|c||c|c|c|c|}
\hline 
\textbf{PBCs} & Extended & Anderson-localized & \textbf{OBCs} & Extended & Skin-localized & Anderson-localized\tabularnewline
\hline 
\hline 
Real & volume-law & area-law & Real & volume-law & area-law & area-law\tabularnewline
\hline 
Looped & log-law & $\backslash$ & Complex & $\backslash$ & area-law & $\backslash$\tabularnewline
\hline 
Mixed & $\backslash$ & area-law & Mixed & $\backslash$ & $\backslash$ & area-law\tabularnewline
\hline 
\end{tabular}
\end{table*}

\subsection{Entanglement phase transitions\label{subsec:EPT}}

We now inspect entanglement transitions in SHNQC, which arise
due to disorder, hopping asymmetry, NHSEs, and their interplay.
The system is initialized in a generic product state of free fermions
$|\Psi_{0}\rangle$, and then evolved by the Hamiltonian $H'$ according
to the Schr\"odinger equation. After a long evolution time, we extract
the bipartite EE of the steady state and investigate its scaling law
vs the (sub)system size. The expected scaling laws
of different phases are summarized in Table \ref{tab:EE}.

Evolved by $H'$, the normalized initial
state $|\Psi_{0}\rangle$ transforms after a time duration $t$ to
\begin{equation}
|\Psi(t)\rangle=\frac{e^{-\frac{i}{\hbar}H't}|\Psi_{0}\rangle}{\sqrt{\langle\Psi_{0}|e^{\frac{i}{\hbar}(H')^{\dagger}t}e^{-\frac{i}{\hbar}H't}|\Psi_{0}\rangle}}.\label{eq:Psit}
\end{equation}
Since $H'$ is non-Hermitian, the dynamics is in general nonunitary.
In numerical calculations, we choose the initial state to be a
Gaussian product state of the form
\begin{equation}
|\Psi_{0}\rangle=\prod_{n=1}^{N}c_{n,\sigma}^{\dagger}|\emptyset\rangle,\label{eq:Psi0}
\end{equation}
where $\sigma=\uparrow$ or $\downarrow$, so that all the
spin-up or spin-down species of the chain are uniformly populated
at the initial time $t=0$. Later, the single-particle
correlator $C(t)$ in position representation has the matrix element
\begin{equation}
C_{m\sigma,n\sigma'}(t)=\langle\Psi(t)|c_{n,\sigma'}^{\dagger}c_{m,\sigma}|\Psi(t)\rangle,\label{eq:Ct}
\end{equation}
where $m,n=1,...,N$, $N$ is the total number of unit cells, and
$\sigma,\sigma'=\uparrow,\downarrow$. Focusing on a subsystem A of
the chain with $l$ degrees of freedom and restricting the indices
of $C(t)$ to this subsystem, we obtain an $l\times l$ block of $C(t)$,
whose spectrum is $\{\xi_{j}(t)|j=1,...,l\}$. At any time
$t>0$, the EE can be derived from the correlation-matrix spectrum
\cite{Kawabata2023,Peschel2009}, i.e.,
\begin{equation}
S(t)=-\sum_{j=1}^{l}\left\{ \xi_{j}(t)\ln\left[\xi_{j}(t)\right]+\left[1-\xi_{j}(t)\right]\ln\left[1-\xi_{j}(t)\right]\right\} .\label{eq:EEt}
\end{equation}
As the bipartite EE of subsystem A, $S(t)$ can be equivalently given
by tracing over all $(L-l)$ degrees of freedom of the complementary
subsystem B, yielding $S(t)=-{\rm Tr}\left[\rho_{{\rm A}}(t)\ln\rho_{{\rm A}}(t)\right]$,
where $\rho_{{\rm A}}(t)={\rm Tr}_{{\rm B}}\left[|\Psi(t)\rangle\langle\Psi(t)|\right]$
defines the reduced density matrix of subsystem A. For the class of
initial state we assumed, the instantaneous EE can be
numerically computed through a QR decomposition procedure, as introduced
in Ref.~\cite{Kawabata2023}. After a long evolution time, the system tends to
reach a steady state, whose EE $\overline{S}$ can be effectively
obtained by averaging $S(t)$ over a late time window $[t_{{\rm s1}},t_{{\rm s2}}]$,
where $t_{{\rm s1}}\gg1$ and $1\ll t_{{\rm s2}}-t_{{\rm s1}}$.
The former (latter) criterion is to ensure that the steady state has
been reached (the erratic oscillations in $S(t)$ have been efficiently
averaged out).

\begin{figure}
\begin{centering}
\includegraphics[scale=0.47]{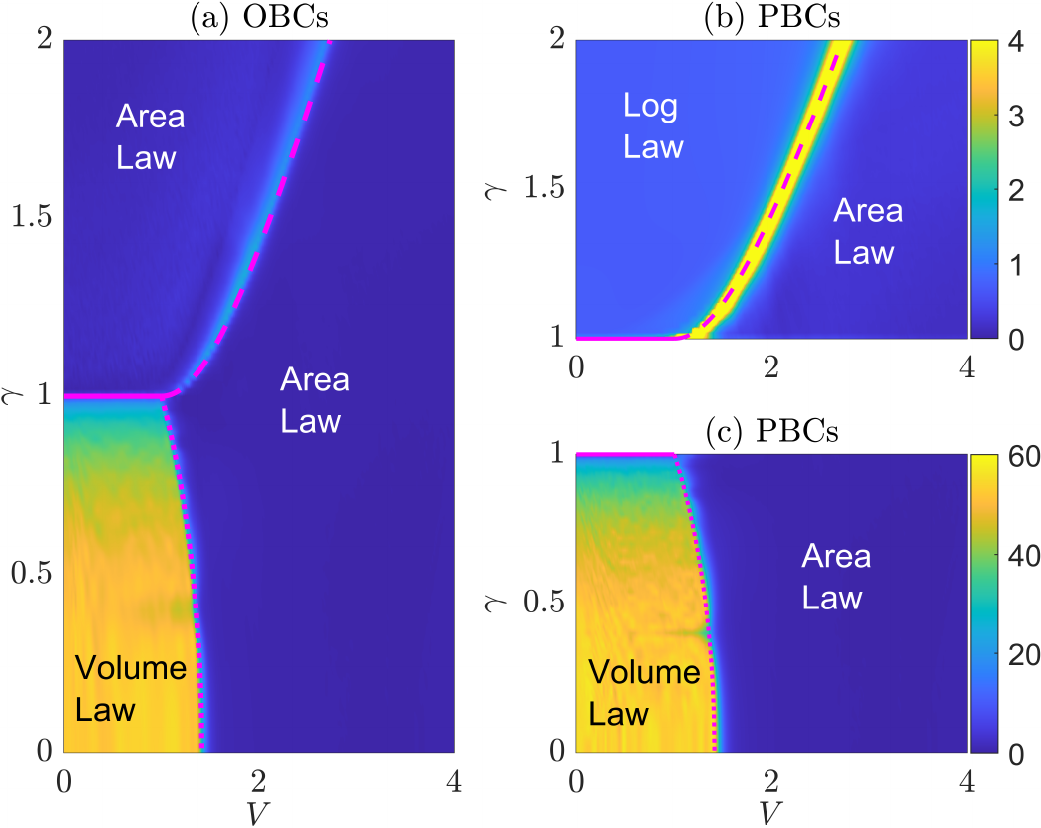}
\par\end{centering}
\caption{Scaling laws of steady-state EE vs the subsystem size under OBCs {[}in (a){]} and
PBCs {[}in (b) and (c){]}. Other system parameters are $J=\Delta=1$,
$\eta=\left(\sqrt{5}-1\right)/2$, and the total number of unit
cells is $N=144$. In (a) and (c), the scaling function $\overline{S}\sim\lambda\sin(\pi l/L)$
is used to extract the coefficient $\lambda$ of the leading-order
term. In (b), the scaling function $\overline{S}\sim\lambda'\ln[\sin(\pi l/L)]$
is employed to pick up the coefficient $\lambda'$ of the leading-order
term. $l$ is the subsystem size. $L=2N$ is the total number of degrees
of freedom.\label{fig:EEvsVGAM}}
\end{figure}

 {In Fig.~\ref{fig:EEvsVGAM}, we report the scaling coefficients of
steady-state EE up to the leading-order under different boundary conditions.
Away from the solid, dashed and dotted phase boundaries in Table
\ref{tab:PB}, we identify three types of scaling behavior in $\overline{S}$
vs the subsystem size $l$, given by
\begin{equation}
\overline{S}\sim\begin{cases}
\lambda\sin\left(\pi l/L\right), & \quad{\rm volume\,law,}\\
\lambda'\ln\left[\sin\left(\pi l/L\right)\right], & \quad{\rm log\:law},\\
O(1), & \quad{\rm area\,law}.
\end{cases}\label{eq:EE}
\end{equation}
In the volume-law regime, the scaling coefficient $\lambda$ is not
constant and, in general, depends on the system parameters. In
the area-law regime, the scaling coefficient is essentially independent
of the subsystem size $l$. In the log-law region emerging only under
PBCs, the scaling coefficient $\lambda'$ is determined by the spectral
topology. When $\gamma$ increases gradually from below to above the
$PT$ phase boundary $\gamma=1$ for $V\in[0,1]$, three spectral loops
will first develop around the three main bands of $H'$ (see 
Fig.~\ref{fig:EPBCOBC}), yielding six Fermi points along the ${\rm Re}E$
axis. When the steady state has been reached after dynamical evolution,
only the energy levels with non-negative ${\rm Im}E$ will be populated
if the initial state is set at half-filling. The result is an emergent
Fermi surface of steady-state that ends just at the six
Fermi points of the spectrum, leading to the scaling coefficient $\lambda'\simeq2$
and an effective central charge $c_{{\rm eff}}\simeq6$. The
further increase in $\gamma$ forces the three spectral loops to merge into
a single loop with two Fermi points along the ${\rm Re}E$ axis.
The scaling coefficient then becomes $\lambda'\simeq2/3$ with an
effective central charge $c_{{\rm eff}}\simeq2$. An opposite process
occurs when the disorder $V$ goes from the left to the
right side of the critical line $\gamma=\sqrt{(V-1)^{2}+1}$. Close
to the left side, the single-looped bulk spectrum will first resolve
into three small loops before being pinned to the ${\rm Re}E$ axis,
leading to an increase in the coefficient $\lambda'$ from
$\simeq2/3$ to $\simeq2$. This also explains why an increase in
the scaling coefficient is observed around the dashed critical line
in Fig.~\ref{fig:EEvsVGAM}(b).}

The observed entanglement transitions are closely related to
the spectrum and localization transitions discussed in the last two
subsections. Below the $PT$ transition threshold $\gamma=1$, the spectrum
of $H'$ is real, and all the bulk eigenstates are extended
for $V<\sqrt{2-\gamma^{2}}$ and Anderson-localized for $V>\sqrt{2-\gamma^{2}}$.
The resulting steady-state EE then follows a volume-law scaling and
an area-law scaling vs the system size in the former and the latter
region regardless of the boundary conditions. Above the $PT$ transition
threshold, the presence of NHSEs under OBCs and looped spectra under
PBCs leads to distinct entanglement phases. Under OBCs, reciprocal
NHSEs tend to pin all the bulk eigenstates to the left and right edges
of the lattice for $V<\sqrt{\gamma^{2}-1}+1$, regardless of whether the
spectrum is real or a mixture of real and complex eigenvalues. After
a time scale of order $\tau\sim L/|J_{\pm}|$, the initial state will
evolve towards the boundaries and becomes skin-localized there,
making the information exchange across the entanglement cut almost
negligible in later time windows. The EE of the steady state
then follows an area-law scaling. Under PBCs, the bulk eigenstates
are extended and the spin-dependent hopping asymmetry allows the initial
state to propagate bidirectionally for $V<\sqrt{\gamma^{2}-1}+1$.
After the steady state has been reached, only the eigenstates of $H'$
with non-negative ${\rm Im}E$ are efficiently populated. Together
with the looped bulk spectrum, we arrive at an effective Fermi surface
consisting of a finite number of extended critical states along the
${\rm Re}E$ axis. The steady-state EE then exhibits a logarithmic scaling law.
On the other hand, disorder
tends to localize all bulk eigenstates in the interior of the
lattice for $V>\sqrt{\gamma^{2}-1}+1$, irrespective of the spectral
constituent. After an early time window, the evolved initial state
becomes exponentially localized by disorder and stops transferring
information across the entanglement cut. The EE
of the steady state then shows an area-law scaling under both PBCs and
OBCs in this regime.

Together, we identify five types of entanglement transitions
in SHNQC that originate from the collaboration among hopping
asymmetry, spin-orbit coupling, and quasiperiodic disorder. Driven
by disorder, three of them manifest as a volume-law-to-area-law
entanglement transition below the $PT$-breaking threshold, an area-law-to-area-law
entanglement transition above the $PT$-breaking threshold under OBCs,
and a log-law-to-area-law entanglement transition in the $PT$-broken
regime under PBCs. They are all unique to the SHNQC.
Two other entanglement transitions are reminiscent of the
clean SHN chain and survive only in the weak disorder regime.
Driven by hopping asymmetry and its interplay with spin-orbit coupling,
these transitions manifest as a volume-law-to-area-law entanglement
transition due to the onset of NHSEs under OBCs, and a volume-law-to-log-law
transition due to $PT$ symmetry-breaking under PBCs. Overall,
we reveal that quasiperiodic disorder could indeed greatly enrich
the categories of entanglement transitions that could arise in SHN-type
systems.

\subsection{Scaling of EE and state profiles at criticality}\label{subsec:crit}

\begin{figure}[!tbp]
\centering
\includegraphics[width=0.95\columnwidth]{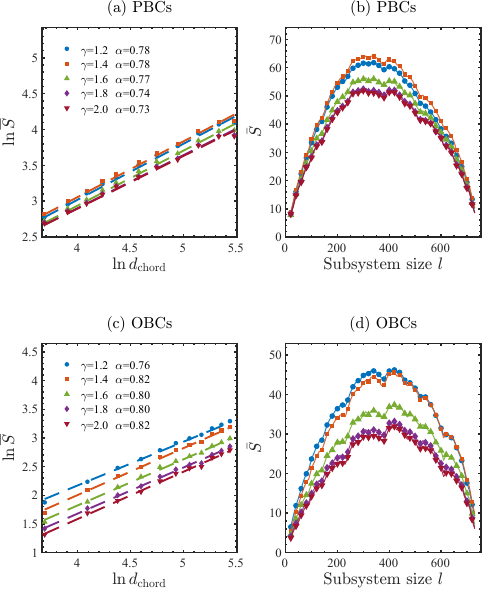}
\caption{Steady-state EE along the phase boundary $V=1+\sqrt{\gamma^{2}-1}$ for $J=\Delta=1$ under PBCs in (a), (b) and OBCs in (c), (d). The dashed lines in (a) and (c) are power-law fits to the data over $20\le l\le L/2$. (b) and (d) show the same data plotted vs the subsystem size $l$. All fits give $R^{2}>0.95$.}\label{fig:critUpper}
\end{figure}

\begin{figure}[!tbp]
\centering
\includegraphics[width=0.95\columnwidth]{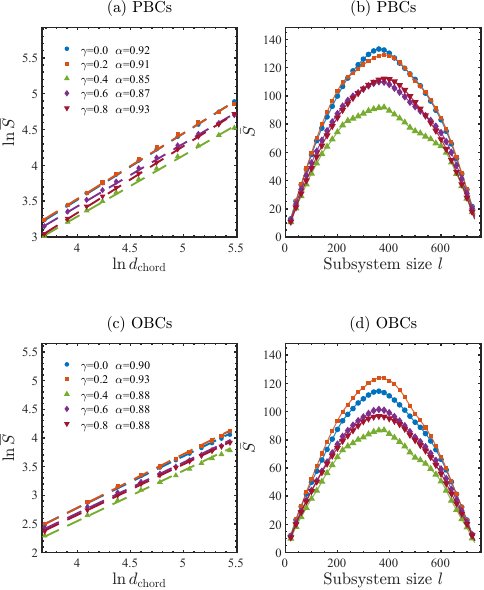}
\caption{Steady-state EE along the phase boundary $V=\sqrt{2-\gamma^{2}}$ for $J=\Delta=1$ under PBCs in (a), (b) and OBCs in (c), (d). The dashed lines in (a) and (c) are the power-law fits to the data over $20\le l\le L/2$. (b) and (d) show the same data plotted vs the subsystem size $l$. All fits give $R^{2}>0.97$.}\label{fig:critLower}
\end{figure}

The steady-state EE at criticality possesses distinctive scaling behaviors.
We first focus on the lower phase boundary $V=\sqrt{2-\gamma^{2}}$ and the upper phase boundary $V=1+\sqrt{\gamma^{2}-1}$ in Fig.~\ref{fig:EEvsVGAM}.
For each point on these boundaries, we set the number of unit cells $N=377$ (system size $L=2N=754$) and scan the subsystem size from $l=20$ up to $l\le L/2$ in steps of ten.
Each steady-state EE curve vs $l$ is then fitted to a power law $\overline{S}(l)=A\,d_{\mathrm{chord}}^{\alpha}$, where
\begin{equation}
d_{\mathrm{chord}}=\begin{cases}
(2L/\pi)\sin(\pi l/L), & \mathrm{OBCs},\\
(L/\pi)\sin(\pi l/L), & \mathrm{PBCs}.
\end{cases}\label{eq:chord}
\end{equation}
We refer to the variable $d_{\mathrm{chord}}$ in Figs.~\ref{fig:critUpper} and \ref{fig:critLower} as the chord length.
The limits with $\alpha\to1$ and $0$ correspond to the volume and area laws in Eq.~\eqref{eq:EE}.

Figure \ref{fig:critUpper} presents the steady-state EE vs the subsystem size along the upper phase boundary. In its left column, each curve is fitted by a straight line in the $\ln\overline{S}$--$\ln d_{\mathrm{chord}}$ plane, and the five curves run nearly parallel. The fitted exponents are $0.73\sim0.78$ with under PBCs and $0.76\sim0.82$ under OBCs. The right column of Fig.~\ref{fig:critUpper} shows the same data vs $l$. Each curve grows sublinearly at small $l$, peaks near $l\simeq L/2$, and drops almost symmetrically when $l>L/2$. Along the lower phase boundary, similar behaviors in the steady-state EE are observed in Fig.~\ref{fig:critLower}. The fitted exponents are $0.85\sim0.93$ under PBCs and $0.88\sim0.93$ under OBCs. The scaling of EE is thus close to a volume law ($\alpha\simeq1$) along this phase boundary. It originates from the fact that when $V=\sqrt{2-\gamma^{2}}$, we have $|J_\pm|=J_{\rm s}=V/2$ for $J=\Delta=1$ in Eqs.~\eqref{eq:calHpA} and \eqref{eq:calHpB}, which reduces the critical points of SHNQC to the self-duality points of two Hermitian AAH models after symmetrization. A genuinely sub-volume scaling of EE arises only along the upper phase boundary, where NHSEs and Anderson localization compete directly.

\begin{figure}[t]
\includegraphics[width=0.95\columnwidth]{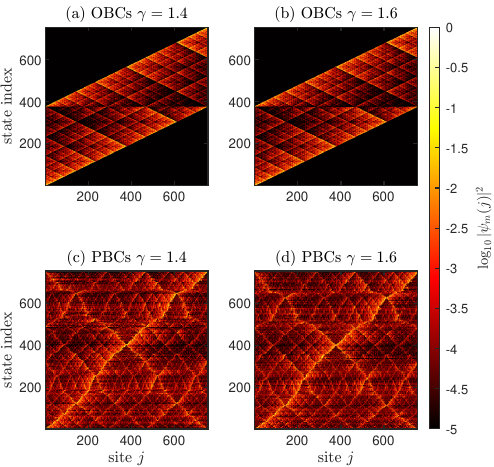}
\caption{Density profiles $|\psi_{m}(j)|^{2}$ at the phase boundary $V=1+\sqrt{\gamma^{2}-1}$ for $J=\Delta=1$. $j=1,\dots,L$ indexes all spin-orbital sites along the chain. In (a) and (b), states in each spin sector are ordered by the peak position $n_0$ of the eigenstate of the symmetrized chain. In (c) and (d), states are ordered by their own peak positions $n_0$.}\label{fig:critStair}
\end{figure}

The emergence of sub-volume EE scalings along the upper critical line may be further understood by
investigating the density profiles of eigenstates, as illustrated in Fig.~\ref{fig:critStair}.
Each state is labeled by the unit cell index $n_{0}$ at which its density $|\psi_{m}(j)|^{2}$ peaks in Figs.~\ref{fig:critStair}(c) and \ref{fig:critStair}(d). In Figs.~\ref{fig:critStair}(a) and \ref{fig:critStair}(b), we stack the $N$ states of one spin sector from bottom to top in the increasing order of $n_{0}$, followed by the $N$ states of the other spin sector in the same order, so that rows $m$ and $m+N$ ($m=1,\dots,N$) share the same peak position $n_{0}(m)$ in the symmetrized chain. Under PBCs, eigenstates are ordered solely by $n_{0}$ without splitting into spin sectors. Along the phase boundary, the eigenstates under OBC are found to be one-sided regardless of whether the spectrum is real ($\gamma<\sqrt{2}$) or complex ($\gamma>\sqrt{2}$). The density profile of each eigenstate forms a plateau that runs from the localization center $n_{0}$ to one edge of the chain, while it drops by more than five orders of magnitude within a few sites towards the other edge. The density profiles thus form the staircases in Figs.~\ref{fig:critStair}(a) and \ref{fig:critStair}(b), whose partial extensions across the entanglement cuts imply the scaling forms of EE in between volume and area laws.

Under PBCs, the density profiles also possess rich features. In Figs.~\ref{fig:critStair}(c) and \ref{fig:critStair}(d), a given profile is found to repeat itself with reduced contrast when the lattice is shifted by a Fibonacci number (Fig.~\ref{fig:resmap}). This self-similarity can be understood by resolving the profile site by site. Decoupling leaves two nonreciprocal chains with hoppings $J_{\pm}$ and the same potential $V_{n}=V\cos(2\pi\eta n)$ (see Appendices \ref{subsec:AppA} and \ref{subsec:AppD} for details). For each spin sector $\sigma\in\{\uparrow,\downarrow\}$, the eigenvalue equation reads
\begin{equation}
J^{\sigma}\psi_{n+1}^{\sigma}+J^{-\sigma}\psi_{n-1}^{\sigma}+V_{n}\psi_{n}^{\sigma}=E\psi_{n}^{\sigma},
\end{equation}
where $J^{\uparrow/\downarrow}=J_{+/-}$, and $-\sigma$ denotes the opposite spin sector of $\sigma$. Dividing by $\psi_{n}^{\sigma}$ and introducing $q_{n}\equiv-J^{\sigma}\psi_{n+1}^{\sigma}/\psi_{n}^{\sigma}$ convert it into a first-order relation between the ratios of neighboring amplitudes,
\begin{equation}
\left|\psi_{n}^{\sigma}/\psi_{n+1}^{\sigma}\right|=\left|J^{\sigma}/q_{n}\right|.\label{eq:qdef}
\end{equation}
Since $V_{n}$ enters only diagonally, we can express $q_n$ as a continued fraction (see Appendix~\ref{subsec:AppD} for details), i.e.,
\begin{equation}
q_{n}=V\cos(2\pi\eta n)-E-J_{+}J_{-}/q_{n-1}.\label{eq:gainD}
\end{equation}
The hoppings enter $q_n$ through the product $J_{+}J_{-}$. Meanwhile, the two spin sectors obey the same recursion and nonreciprocity arises explicitly in the prefactor $|J^{\sigma}|$. When $|q_{n}|<|J^{\sigma}|$ ($|q_{n}|>|J^{\sigma}|$) the amplitude $\psi_n^\sigma$ decays (grows) from left to right along the chain. Since all other parameters in Eq.~\eqref{eq:gainD} are fixed and only the onsite potential varies from site to site, the profile of each eigenstate is necessarily regulated by the quasiperiodic potential.

Equation~\eqref{eq:gainD} builds the profile one site at a time. The envelope over a macroscopic scale is an accumulated product modulated by two decay rates from the nonreciprocity and onsite potential. Away from $\gamma=\sqrt{2}$ (where $J_{-}=0$ and $J_{\rm s}=\sqrt{J_{+}J_{-}}=0$), we factor out the nonreciprocity via the transformation $\psi_{n}^{\sigma}=\rho_{\sigma}^{\,n}\chi_{n}$ with $\rho_{\sigma}^{2}=J^{-\sigma}/J^{\sigma}$ [matching $\rho_{\pm}$ of Eq.~\eqref{eq:rhopm} in Appendix~\ref{subsec:AppC}], which maps the system onto a symmetric chain with equal left and right hoppings for the amplitude $\chi_{n}$, i.e.,
\begin{equation}
J_{\rm s}\left(\chi_{n+1}+\chi_{n-1}\right)+V\cos(2\pi\eta n)\chi_{n}=E\chi_{n},
\label{eq:symD}
\end{equation}
This is the Hermitian AAH chain for $\gamma<\sqrt{2}$ and a non-Hermitian AAH chain with imaginary hopping $J_{\rm s}=i|J_{\rm s}|$ for $\gamma>\sqrt{2}$, as recalled in Appendices \ref{subsec:AppC} and~\ref{subsec:AppD}. $\rho_{\sigma}$ is common to all eigenstates in spin sector $\sigma$, with $|\rho_{\sigma}|=|\beta_{\sigma}|$ matching the GBZ radius of Eq.~\eqref{eq:GBZpm} and $\rho_{\uparrow}=\rho_{\downarrow}^{-1}$. Defining the inverse skin length $\kappa_{0}\equiv\ln\sqrt{|J_{+}/J_{-}|}\geq0$, we find $|\rho_{\uparrow}|=e^{-\kappa_{0}}$ and $|\rho_{\downarrow}|=e^{+\kappa_{0}}$.
The eigenstate distribution of a spin sector is thus its symmetrized part $\chi_{n}$ multiplied by an exponential skin envelope, which pushes the $\uparrow$ ($\downarrow$) states towards the left (right) edge of the chain.

For $V>2|J_{\rm s}|$ (with $\gamma\neq\sqrt{2}$), the solutions of Eq.~\eqref{eq:symD} are localized states. The amplitude $\chi_{n}$ of each state drops exponentially on both sides away from its center of localization $n_{0}$. The rate $\kappa_{q}$ of this decay is the Lyapunov exponent. The ordinary Hermitian case arises when $J_{\rm s}\in\mathbb{R}$ ($\gamma<\sqrt{2}$). For imaginary $J_{\rm s}$ ($\gamma>\sqrt{2}$), only $|J_{\rm s}|$ enters the decay rate $\kappa_q$, which is energy independent, i.e.,
\begin{equation}
\kappa_{q}=\ln[V/(2|J_{\rm s}|)],\qquad V>2|J_{\rm s}|.
\label{eq:lamqD}
\end{equation}
Equation~\eqref{eq:lamqD} follows from the self-duality of the AAH chain~\cite{Aubry1980} for real $J_{\rm s}$ and is derived in Appendix~\ref{subsec:AppD}.
When $\gamma=\sqrt{2}$ ($J_{-}=J_{\rm s}=0$), the decoupled chains become unidirectional and both $\kappa_{0}$ and $\kappa_{q}$ diverge. 
The two rates $\kappa_{0}$ and $\kappa_{q}$ define two decay lengths $\ell_{0}\equiv1/\kappa_{0}$ and $\ell_{q}\equiv1/\kappa_{q}$ for the amplitudes due to nonreciprocity and disorder. Since $|\chi_{n}|$ drops from $n_{0}$ on both sides while the skin factors $e^{\mp\kappa_{0}n}$ decay on one side and grow on the other, the two rates add on one side of $n_{0}$ and subtract on the opposite side. Their compromise thus leads to one-sided density profiles observed in our system and also in other non-Hermitian AAH chains \cite{Jiang2019,Li2024}.

Along the upper phase boundary (for $\gamma\neq\sqrt{2}$), we have $J_{+}=V_{c}/2$ and hence
\begin{equation}
{V_{c}}/(2|J_{\rm s}|)=\sqrt{{J_{+}}/{|J_{-}|}}=e^{\kappa_{0}},
\label{eq:critLen}
\end{equation}
which gives $\kappa_{q}=\kappa_{0}$ and $\ell_q=\ell_0$.
The two decay rates around $n_{0}$ then satisfy
\begin{equation}
\kappa_{+}=\kappa_{q}-\kappa_{0}=0,\qquad \kappa_{-}=\kappa_{q}+\kappa_{0}=2\kappa_{0}\neq0.
\label{eq:lyap}
\end{equation}
The density profile is thus flat from $n_{0}$ to one edge of the chain and decays as $e^{-2\kappa_{-}|n-n_{0}|}=e^{-4\kappa_{0}|n-n_{0}|}$ towards the other edge.
This explains the staircases observed in Figs.~\ref{fig:critStair}(a) and~\ref{fig:critStair}(b).
Each plateau arises because the exponential decay of $\chi_{n}$ is canceled by the skin-effect envelope on the same side.
For $V>V_{c}$, one has $\kappa_{+}=\ln(V/V_{c})$, so that the plateau acquires a tilt that grows with detuning.

\begin{figure}[!tbp]
\centering
\includegraphics[width=0.95\columnwidth]{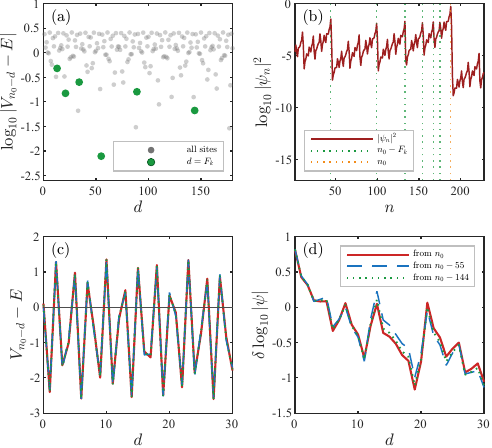}
\caption{Fibonacci resonances in eigenstates under PBCs for the spin $\uparrow$ sector. The system has $N=377$ unit cells and parameters $J=\Delta=1$, $\gamma=1.4$, $V=V_{c}=1+\sqrt{\gamma^{2}-1}$. The state with maximal density at $n_{0}=188$ and energy $E=0.6215$ is shown. (a) Difference of the onsite potential from $E$, $\log_{10}|V_{n_{0}-d}-E|$, vs the distance $d$ to the left of $n_0$. Gray points are all sites, and green points are the sites with Fibonacci distances $d=F_{k}$. (b) Density profile of the same state, $\log_{10}|\psi_{n}|^{2}$, vs $n$. The dotted lines mark $n_{0}-F_{k}$ and the orange line marks $n_{0}$. (c) Potential differences $V_n-E$ seen from the three origins $n_{0}$, $n_{0}-55$ and $n_{0}-144$. (d) Logarithm of the amplitude measured from the same three origins. Each curve is shifted by its mean over the first $12$ sites.}\label{fig:fibEcho}
\end{figure}

\begin{figure}
\centering
\includegraphics[width=0.85\columnwidth]{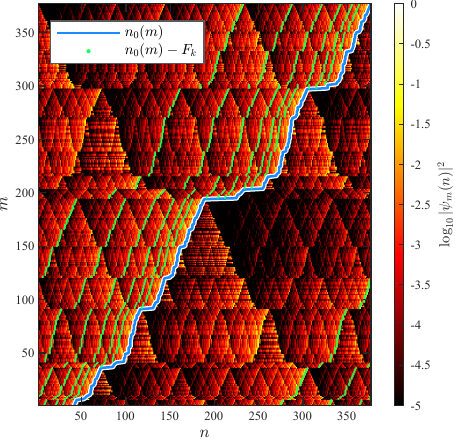}
\caption{Fibonacci ladders in the sorted eigenstates under PBCs at the upper phase boundary. System parameters are the same as those in Fig.~\ref{fig:fibEcho}. $n$ labels the unit cells and $m$ labels the $N=377$ spin-up eigenstates, sorted by their peak positions $n_{0}(m)$ (in cyan). Green markers are drawn at $n_{0}(m)-F_{k}$ for $F_{k}=13,21,34,55,89,144$.}\label{fig:resmap}
\end{figure}

\begin{figure}
\centering
\includegraphics[width=0.85\columnwidth]{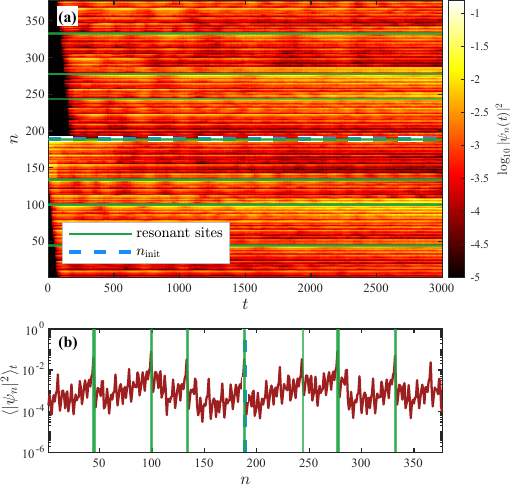}
\caption{Fibonacci structure of a wave packet. Parameters are the same as in Fig.~\ref{fig:fibEcho}. (a) Density $\log_{10}|\psi_{n}(t)|^{2}$ in the $n$--$t$ plane for a particle launched at $n_{\rm init}=189$ (dashed cyan). Solid green lines mark the sites whose potential is resonant with the launch site, $|V_{n}-V_{n_{\rm init}}|<\epsilon$ with $\epsilon=0.1$. (b) Long-time average $\overline{|\psi_{n}(t)|^{2}}$ vs $n$ on a logarithmic scale, with the same green lines. }\label{fig:packet}
\end{figure}

The density profiles of eigenstates under PBCs are also nontrivial. The sub-volume exponent ($0<\alpha<1$) calls for a site-resolved look at the internal structure of individual states. Under PBCs, no stairs attached to a boundary survive around the ring [Figs.~\ref{fig:critStair}(c),(d)]. Nevertheless, each PBC eigenstate obeys the same recursion Eq.~\eqref{eq:gainD}, leading to the Fibonacci ladders in Figs.~\ref{fig:fibEcho}--\ref{fig:packet}.
The density profiles in Fig.~\ref{fig:fibEcho} belong to the $\uparrow$ sector. The corresponding state in the $\downarrow$ sector follows from $J_{+}\leftrightarrow J_{-}$ and carries its envelope on the opposite side of the chain.

For an eigenstate centered at $n_{0}=188$, Fig.~\ref{fig:fibEcho}(a) shows the difference between its energy and the local potential ($|V_{n_{0}-d}-E|$) vs the distance $d$ to the left of $n_{0}$. While the gray points spread randomly, the green ones sit at the Fibonacci distances $d=13$, $21$, $34$, $55$, $89$ and $144$. The deepest one at $d=55$ is two orders of magnitude below the typical value. Figure \ref{fig:fibEcho}(b) shows the density of the same state, whose local maxima align with the dotted lines at $n_{0}-F_{k}$. These features follow from the arithmetic of the golden ratio. As shown below and explained further in Appendix~\ref{subsec:AppD}, the amplitude can be enhanced when $V_{n}\simeq E$. With $\eta=(\sqrt{5}-1)/2$, the potential difference at two sites separated by a Fibonacci number reads
\begin{equation}
V_{n-F_{k}}-V_{n}=2V\sin(\pi\eta F_{k})\sin(2\pi\eta n-\pi\eta F_{k}).
\label{eq:echopot}
\end{equation}
As $|F_{k}\eta-F_{k-1}|=\eta^{k}$, we find $|\sin(\pi\eta F_{k})|\simeq\pi\eta^{k}$, so that the potential is almost invariant under a shift by $F_{k}$ and the error decreases exponentially with $k$. At $V=V_{c}$ the bound $2\pi V\eta^{k}$ gives $0.26$, $0.1$ and $0.04$ for $F_{k}=21$, $55$ and $144$, while the differences $|V_{n_{0}-F_{k}}-V_{n_{0}}|$ are $0.25$, $0.095$ and $0.036$. At $n_{0}$, we find $|V_{n_{0}}-E|=0.1$, which is an order of magnitude below the typical value $|V_{n}-E|\simeq1.3$ of the gray points, and the difference at site $n_{0}-F_{k}$ remains small since $V_{n_{0}-F_{k}}\simeq V_{n_{0}}$ as shown in Fig.~\ref{fig:fibEcho}(a). Figures \ref{fig:fibEcho}(c) and \ref{fig:fibEcho}(d) show the consequence directly. The potential seen from the sites $n_{0}$, $n_{0}-55$, $n_{0}-144$ and the logarithm of the amplitude measured from the same three origins are very close to each other.

In summary, since the states are built by iterating Eqs.~\eqref{eq:qdef} and \eqref{eq:gainD}, a recurring value of the potential can produce a maximum in the density profile (see Appendix~\ref{subsec:AppD} for more details). Whenever the local potential approaches $E$ while $|V_{n}-E| \gg |J_{+}J_{-}/q_{n-1}|$, one has $|q_{n}|\simeq|V_{n}-E|$, and Eq.~\eqref{eq:qdef} reduces to
\begin{equation}
|\psi^{\sigma}_{n}|/|\psi^{\sigma}_{n+1}|\simeq{|J^{\sigma}|}/{|V_{n}-E|}.
\label{eq:gain}
\end{equation}
The enhancement of the density profile is therefore driven by the resonance $V_{n}\simeq E$ that can recur at Fibonacci distances. We note that the recursion in the density profile is hierarchical. A resonance at $n_{0}$ can lead to secondary maxima at $n_{0}-F_{k}$. We refer to these maxima as Fibonacci echoes. The plateau thus carries a nested ladder of maxima with comparable weights.

Figure~\ref{fig:resmap} arranges the $N=377$ eigenstates of the spin up sector in the order of the position $n_{0}(m)$ of their dominant maximum.
Each row shows $\log_{10}|\psi_{m}(n)|^{2}$ of a single state. The cyan line is the ridge $n_{0}(m)$. The green markers follow the same ridge at the fixed offsets $F_{k}$ and coincide with the secondary maxima in most rows. The dominant ridge $n_{0}(m)$ and the accompanying Fibonacci ladder are two aspects of the same mechanism. The former is set by the primary resonance $V_{n_{0}}\simeq E_{m}$ that fixes where each state peaks. The latter is the echo of that resonance under the shift of $F_{k}$. The preferred direction is reversed in the spin-down sector, as the two sectors are related by $J_{+}\leftrightarrow J_{-}$.

We can observe the same Fibonacci structure in dynamics. Figure~\ref{fig:packet} follows a wave packet launched at the site $n_{\rm init}=189$ ($L=2N=754$) up to time $t=3000$ under PBCs. We find that the wave packet does not spread uniformly along the chain. After a transient time window, it settles on an envelope whose bright ridges remain at a fixed set of sites. The time-averaged density in Fig.~\ref{fig:packet}(b) exhibits a series of pronounced peaks with Fibonacci spacings, similar to those observed in the density profiles of eigenstates.
This one-sided Fibonacci ladder is specific to the upper phase boundary. Below it the states are extended under PBCs, and above it they localize exponentially into a single peak. While the Hermitian AAH model also shows Fibonacci echoes at its critical point, they are left-right symmetric rather than restricted to a one-sided plateau (see Appendix~\ref{subsec:AppD}).

We can now understand the sub-volume scaling of EE at criticality via the density profiles. In Fig.~\ref{fig:fibEcho}(b), the density profile is neither exponentially localized nor uniformly extended. On the $\kappa_{+}=0$ plateau, resonant maxima ($V_{n}\simeq E$) of comparable heights are separated by deep off-resonant regions of strongly suppressed density. Since only modes that maintain appreciable weights on both sides of an entanglement cut can contribute to the EE of steady states, as the resonant connections across the cut are sparse and repeat self-similarly across scales (as shown by the collapse in Fig.~\ref{fig:fibEcho}(d)), the number of active cross-cut modes is expected to grow sublinearly with the subsystem size $l$, producing the power-law sub-volume scaling in Fig.~\ref{fig:critUpper}.

The phase boundary vs $V$ along $\gamma=\Delta=1$ needs a separate treatment, as the two spin sectors cannot be decoupled there. At this boundary, the nonreciprocal spin-orbit matrix $B=(i\gamma\sigma_{z}+\Delta\sigma_{x})/(2i)$ is nilpotent ($B^{2}=(\gamma^{2}-\Delta^{2})\sigma_{0}/4=0$). The $H(k)$ in Eq.~\eqref{eq:Hk} is then defective at each $k$ with $\sin k\neq0$, making the similarity transformation $\mathcal{V}$ in Sec.~\ref{sec:SHNM} non-invertible.
Nevertheless, the rotation $W_{\mathrm{spin}}=(1/\sqrt{2})\bigl(\begin{smallmatrix}1&1\\-i&i\end{smallmatrix}\bigr)$ brings the real-space Hamiltonian into a block upper-triangular form under both PBCs and OBCs, i.e.,
\begin{equation}
H_{\mathrm{blk}}=\begin{pmatrix}H_{\mathrm{AAH}} & H_{+-}\\ 0 & H_{\mathrm{AAH}}\end{pmatrix}.
\label{eq:Hhoriz}
\end{equation}
Here, $H_{\mathrm{AAH}}$ is the Hermitian AAH chain with hopping $J/2=0.5$ and potential $V_{n}=V\cos(2\pi\eta n)$. $H_{+-}$ is an antisymmetric nearest-neighbor pumping block with hoppings $\pm1$. Since the two diagonal blocks are identical, the spectrum remains real for all $V$. $V=J=1$ marks the triple point where the three critical lines meet and $H_{\mathrm{AAH}}$ itself reaches self-duality.

\begin{figure}[!tbp]
\centering
\includegraphics[width=0.9\columnwidth]{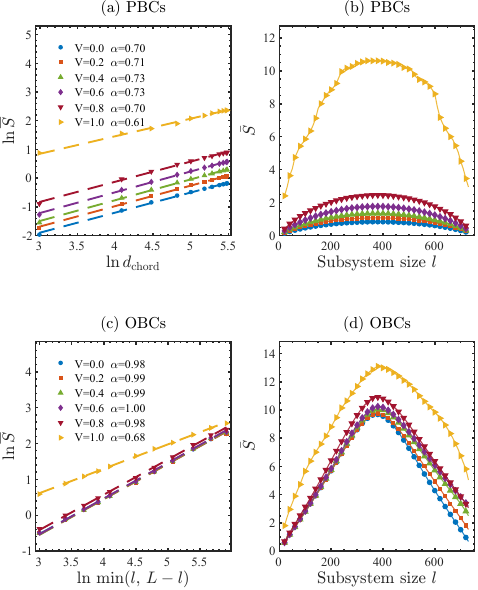}
\caption{Steady-state EE along phase boundary $\gamma=\Delta=1$ ($V\in[0,1]$) for $N=377$ unit cells ($L=754$), $J=1$ under PBCs in (a), (b) and OBCs in (c), (d). (a) and (c): $\ln\overline{S}$ vs $\ln d$, with the $d_{\mathrm{chord}}$ of Eq.~\eqref{eq:chord} under PBCs and $d_{\min}=\min(l,L-l)$ under OBCs. The profiles under OBCs in (d) are piecewise linear up to $l=L/2$. The symbols mark data points, and the dashed lines are the power-law fits. (b) and (d): the same data against the subsystem size $l$ on linear axes. The pumping suppresses the EE under PBCs for $V\le0.8$, whereas under OBCs the rising branch stays linear in $l$ for $V\le0.8$ and bends below the linear form at $V=1$ ($\alpha\simeq0.68$).}\label{fig:critHoriz}
\end{figure}

\begin{figure}[!tbp]
\centering
\includegraphics[width=0.95\columnwidth]{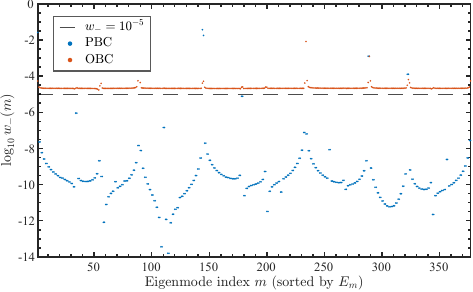}
\caption{Residual-sector weight $\log_{10}w_{-}(m)$ of the $N=377$ partner eigenstates on the phase boundary ($\gamma=\Delta=1$, $J=1$, $V=0.4$), sorted by $E_{m}$. The weight of each partner eigenstate in the $-$ sector is $w_{-}(m)=(1+g_{m}^{2})^{-1}$ and $g_{m}$ is given by Eq.~\eqref{eq:AppE_g2}. The dashed line marks the reference value $w_{-}=10^{-5}$.}
\label{fig:wminus}
\end{figure}

Figure~\ref{fig:critHoriz} shows the steady-state EE for $N=377$ unit cells starting from the same initial state of Eq.~\eqref{eq:Psi0} with $\sigma=\uparrow$ and averaged over $t\in[9\times10^{4},10^{5}]$ under PBCs and $t\in[10^6,10^7]$ under OBCs. Under PBCs, the upper-triangular term $H_{+-}$ in Eq.~\eqref{eq:Hhoriz} drives the occupation almost completely into the zero-mode sector of $B$. The late-time weight in this sector, given by $P_{+}=N^{-1}\sum_{n=1}^{N}\overline{\langle\Psi(t)|c_{n,+}^{\dagger}c_{n,+}|\Psi(t)\rangle}$ with $c_{n,+}=(c_{n,\uparrow}+ic_{n,\downarrow})/\sqrt{2}$, goes beyond $0.99$ for all $V\in[0,0.8]$. Up to $\mathcal{O}(1-P_{+})$, the $N$ fermions fill the $N$ orbitals in the $+$ sector and form a product-like state with a trivial subsystem correlator, leaving only the $\mathcal{O}(1)$ unpumped modes to generate entanglement.
In addition to the $N$ pure-$+$ eigenstates, $H_{\mathrm{blk}}$ has $N$ partner eigenstates that carry weight in the $-$ sector when the spectrum of $H_{\mathrm{AAH}}$ is nondegenerate (see Appendix~\ref{subsec:AppE}). Under PBCs, because the extended $\pm k$ levels of $H_{\mathrm{AAH}}$ are nearly degenerate and strongly coupled by $H_{+-}$, the $-$ sector weight of almost all partner eigenstates collapses to $10^{-11}\sim10^{-8}$, leaving only a few of the $N$ modes above $10^{-5}$ in Fig.~\ref{fig:wminus}. 
The EE is thus strongly suppressed. Finite-size fitting against $d_{\mathrm{chord}}$ gives $\alpha\simeq0.7$, while the half chain scaling $\overline{S}(l_{\mathrm{mid}})\propto N^{\alpha_{N}}$ (with $l_{\mathrm{mid}}=2\lfloor N/2\rfloor$) over $N$ yields $\alpha_{N}\simeq0$, confirming an $\mathcal{O}(1)$, $N$-independent (area-law) behavior rather than a volume- or sub-volume-law growth. Only at the triple point $V=1$, where $H_{\mathrm{AAH}}$ becomes critical and its spectral gaps lift the $\pm k$ near-degeneracy, does the EE recover sub-volume scaling ($\alpha\simeq0.6$) under PBCs.

Under OBCs, boundary reflections prevent complete pumping ($P_{+}\gtrsim0.98$), leaving unpumped bulk modes that produce a Page-like linear profile in $l$ for $V\in[0,1)$. The steady-state EE becomes five to ten times larger. Across both boundary conditions, the EE scales with the unpumped fermion number $N(1-P_{+})$ at nearly the same rate, $\overline{S}(l_{\mathrm{mid}})/[N(1-P_{+})]\approx1.5$--$1.8$.
Under OBCs, both $N(1-P_+)$ and $\overline{S}(l_{\mathrm{mid}})$ grow sublinearly with $N$. The fitted exponent $\alpha_N$ of the half-chain EE ranges from $0.45$ to $0.48$ for the five values of $V<1$ in Fig.~\ref{fig:critHoriz} and is about $0.41$ at $V=1$. Overall, the three phase boundaries of Fig.~\ref{fig:EEvsVGAM} exhibit distinct critical entanglement behaviors: the lower boundary remains close to a volume law governed by the symmetric critical states of two self-dual AAH chains, the upper boundary shows genuine sub-volume scaling driven by one-sided eigenstates carrying a self-similar Fibonacci ladder, and the horizontal boundary is governed by upper-triangular pumping.

\subsection{General phase diagram}\label{subsec:GPD}

\begin{figure}
\begin{centering}
\includegraphics[scale=0.49]{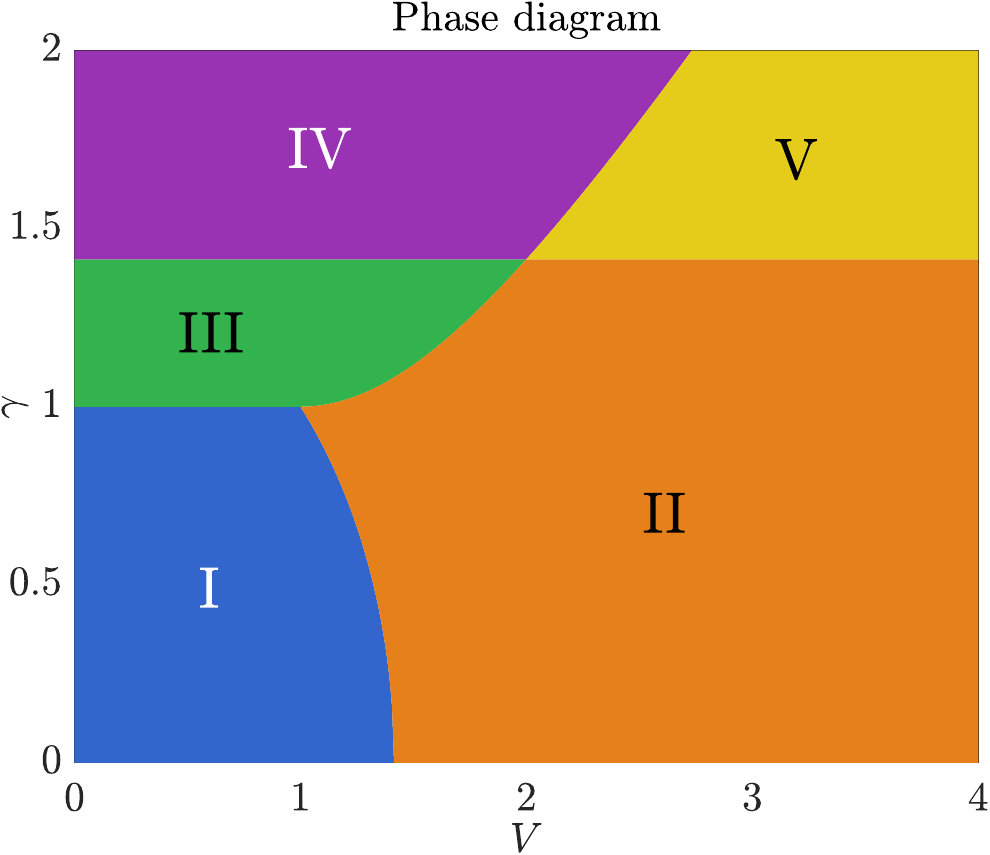}
\par\end{centering}
\caption{ {Phase diagram of SHNQC. Phase I: real spectrum, extended, volume-law
entangled. Phase II: real spectrum, Anderson-localized, area-law entangled.
Phase III: real (looped) spectrum, skin-localized (extended), area-law
(log-law) entangled under OBCs (PBCs). Phase IV: complex (looped)
spectrum, skin-localized (extended), area-law (log-law) entangled
under OBCs (PBCs). Phase V: mixed spectrum, Anderson-localized, area-law
entangled.} \label{fig:PD}}
\end{figure}

Theoretical and numerical studies in this section allow
us to establish a general phase diagram of SHNQC, as shown in 
Fig.~\ref{fig:PD}. The phase boundaries in Table \ref{tab:PB} divide
the $V$-$\gamma$ parameter space into five phase regions. Phase
I, which survives under relatively weak disorder and hopping asymmetry,
is inherited from the clean SHN model. It holds real spectrum, extended
bulk states, and volume-law steady-state entanglement regardless of
boundary conditions. The increase in $\gamma$ further drags the localization
transition boundary between phases I and II towards a weaker disorder
regime due to the competition between hopping asymmetry and spin-orbit
coupling {[}see Eq.~(\ref{eq:PB1}){]}. Phase II corresponds to
an Anderson localized phase with real spectrum and area-law scaled
steady-state EE irrespective of boundary conditions. It is caused
by quasiperiodic disorder and thus is absent in the original SHN
model. This phase also survives beyond the $\gamma=\Delta$ threshold
of the clean system, as the bulk disorder is strong enough to enforce
a real eigenspectrum and suppress NHSEs. Phase III, which emerges
with relatively weak disorder and stronger hopping asymmetry, represents
another descendant of the clean SHN chain. It possesses looped bands
(real spectrum), extended (skin-localized) bulk states, and log-law
(area-law) scaled steady-state EE under PBCs (OBCs). It is separated
from phase I by a triple phase transition of simultaneous $PT$-breaking, skin-localization,
and suppression of entanglement. Meanwhile, the collaboration
between hopping asymmetry and spin-orbit coupling pushes the Anderson-localization
phase boundary towards a stronger disorder regime, as already indicated
in Eq.~(\ref{eq:PB2}). Moving from phases III to II through the
phase boundary, we encounter another triple phase transition of 
$PT$-breaking, Anderson localization, and suppression of entanglement.
Phase IV shares the same localization and entanglement features
with phase III. Nevertheless, they reveal different spectral compositions
under OBCs, with the complex spectrum of phase IV originating from
imaginary hoppings induced by strong hopping asymmetry. Similar distinctions
occur between phases II and V, with the latter holding partially
complex eigenvalues due to strong hopping asymmetry even when all
the bulk eigenstates are Anderson localized. In contrast to the simple
phase diagram of the SHN model in Fig.~\ref{fig:PD0} and the scalar Hatano-Nelson
quasicrystal \cite{Jiang2019,Longhi2019,Longhi2019a,Zeng2020}, we conclude that the quasiperiodic disorder
of SHNQC indeed induces and greatly enriches the phases and
transitions that could arise due to its interplay with asymmetric hoppings and spin-orbit couplings.

\section{Conclusion and discussion}\label{sec:Conclusion}

In this work, we studied a one-dimensional SHN chain with an incommensurate onsite potential. A local similarity transformation decouples the model into two nonreciprocal AAH chains, allowing the phase boundaries to be obtained analytically and providing a unified description of spectral, localization, and entanglement properties. The resulting phase diagram demonstrates that nonreciprocity, quasiperiodic disorder, and spin-orbit coupling jointly generate $PT$-breaking, Anderson localization, and NHSEs in different parameter regions. In particular, steady-state EE serves as a sensitive diagnostic that distinguishes extended, skin-localized, and Anderson-localized phases through volume, log, and area-law scalings under different boundary conditions.

Under PBCs, the system exhibits a $PT$-breaking transition under weak disorder and Anderson localization under disorder strengths that depend on whether the $PT$ symmetry is broken or not. These transitions are accompanied by entanglement transitions from the volume- or log-law to the area-law scaling. When nonreciprocity is strong enough, complex energies can survive even in the Anderson-localized regime, showing that spectral and localization transitions are not necessarily tied together. Under OBCs, the competition between skin and Anderson localization leads to a localization-to-localization transition mediated by critical states, together with an area-law-to-area-law entanglement transition and sub-volume critical scaling.

Our work thus establishes SHNQC as a unique platform where $PT$ symmetry, NHSEs, Anderson localization, and entanglement transitions can be explored in a unified manner. Analytical phase boundaries and entanglement-based diagnostics offer practical ways to distinguish different localization mechanisms that are otherwise difficult to separate. Future studies may extend this framework to interacting systems, higher-dimensional lattices, and broader symmetry classes. Given the rapid advances in quantum simulators, our model and its physics should be testable in experimental settings such as mechanical or acoustic metamaterials \cite{Brandenbourger2019,Ghatak2020,Scheibner2020,Zhang2021ac,Gao2024}
and topolectrical circuits \cite{Hofmann2020,Zhu2023}. Since EE has also been measured in cold atoms \cite{Islam2015,Kaufman2016}, trapped ions \cite{Linke2018,Brydges2019}, and superconducting quantum processors \cite{Koh2023,Google2023}, the critical sub-volume scaling predicted here should be within reach of current quantum experiments.

\begin{acknowledgments}
 This work is supported by the Shandong Provincial Natural Science Foundation (Grant No.~ZR2026QB21), the National Natural Science Foundation of China (Grant No.~12275260), and the Fundamental Research Funds for the Central Universities (Grant No.~202364008).
\end{acknowledgments}

\appendix
\section{Similarity transformation\label{subsec:AppA}}
In this Appendix, we explain how to block-diagonalize the Hamiltonian
of our SHNQC via a local similarity transformation, which is applicable under both PBCs and OBCs.
 {In momentum space, the Bloch Hamiltonian of SHN model can be cast
into a block-diagonalized form. Expressing $H(k)$ in Eq.~(\ref{eq:Hk})
as $H(k)=H_{0}(k)+H_{1}(k)$, with $H_{1}(k)=(i\gamma\sigma_{z}+\Delta\sigma_{x})\sin k$,
the transformation matrices ${\cal V}$ and ${\cal V}^{-1}$ are just
the right and left eigenvectors of $H_{1}(k)$. By diagonalizing $H_{1}(k)$,
we find its right and left eigenvectors $|\varphi_{\pm}\rangle$ and
$\langle\tilde{\varphi}_{\pm}|$ as
\begin{alignat}{1}
|\varphi_{\pm}\rangle= & \frac{1}{\sqrt{2\lambda_{\pm}(\lambda_{\pm}-i\gamma)}}\begin{bmatrix}\Delta\\
\lambda_{\pm}-i\gamma
\end{bmatrix},\label{eq:REV}\\
\langle\tilde{\varphi}_{\pm}|= & \frac{1}{\sqrt{2\lambda_{\pm}(\lambda_{\pm}-i\gamma)}}\begin{bmatrix}\Delta & \lambda_{\pm}-i\gamma\end{bmatrix},\label{eq:LEV}
\end{alignat}
where $\lambda_{\pm}=\pm\lambda=\pm i\sqrt{\gamma^{2}-\Delta^{2}}$.
The similarity transformations are then given by
\begin{alignat}{1}
{\cal V}= & \begin{bmatrix}\frac{\Delta}{\sqrt{2\lambda(\lambda-i\gamma)}} & \frac{\Delta}{\sqrt{2\lambda(\lambda+i\gamma)}}\\
\frac{(\lambda-i\gamma)}{\sqrt{2\lambda(\lambda-i\gamma)}} & \frac{-(\lambda+i\gamma)}{\sqrt{2\lambda(\lambda+i\gamma)}}
\end{bmatrix},\label{eq:calV}\\
{\cal V}^{-1}= & \begin{bmatrix}\frac{\Delta}{\sqrt{2\lambda(\lambda-i\gamma)}} & \frac{(\lambda-i\gamma)}{\sqrt{2\lambda(\lambda-i\gamma)}}\\
\frac{\Delta}{\sqrt{2\lambda(\lambda+i\gamma)}} & \frac{-(\lambda+i\gamma)}{\sqrt{2\lambda(\lambda+i\gamma)}}
\end{bmatrix}.\label{eq:calVinv}
\end{alignat}
Here, ${\cal V}$ and ${\cal V}^{-1}$ are independent of $k$,
which means that they only act locally between spin degrees of freedom
in each unit cell. It can be verified that ${\cal V}{\cal V}^{-1}={\cal V}^{-1}{\cal V}=\sigma_{0}$,
${\cal V}^{-1}H_{0}(k){\cal V}=J\cos k\sigma_{0}$, and ${\cal V}^{-1}H_{1}(k){\cal V}=\lambda\sin k\sigma_{z}$.
Therefore, we find
\begin{alignat}{1}
{\cal H}(k)= & {\cal V}^{-1}H(k){\cal V}={\cal V}^{-1}[H_{0}(k)+H_{1}(k)]{\cal V}\nonumber \\
= & J\cos k\sigma_{0}+i\sqrt{\gamma^{2}-\Delta^{2}}\sin k\sigma_{z},\label{eq:calHkApp}
\end{alignat}
as reported in Eq.~(\ref{eq:calHk}) of the main text.
Note that the energy spectrum of the system is invariant under
transformation.}

 {Since the transformations ${\cal V}$ and ${\cal V}^{-1}$ are internal,
their expressions $\mathsf{V}$ and $\mathsf{V}^{-1}$ in real space
can be directly obtained as
\begin{equation}
\mathsf{V}=\sum_{n}{\bf c}_{n}^{\dagger}{\cal V}{\bf c}_{n},\qquad\mathsf{V}^{-1}=\sum_{n}{\bf c}_{n}^{\dagger}{\cal V}^{-1}{\bf c}_{n}.\label{eq:VVinv}
\end{equation}
Applying them to the Hamiltonian $H$ in
Eq.~(\ref{eq:H}), we find
\begin{equation}
{\cal H}=\mathsf{V}^{-1}H\mathsf{V}=\begin{bmatrix}{\cal H}_{\uparrow} & \mathbb{O}_{N}\\
\mathbb{O}_{N} & {\cal H}_{\downarrow}
\end{bmatrix},\label{eq:calH}
\end{equation}
where $\mathbb{O}_{N}$ is the $N\times N$ zero matrix of $N$
unit cells. The subsystem Hamiltonians are given by
\begin{alignat}{1}
{\cal H}_{\uparrow}= & \sum_{n}\left(J_{+}c_{n,\uparrow}^{\dagger}c_{n+1,\uparrow}+J_{-}c_{n+1,\uparrow}^{\dagger}c_{n,\uparrow}\right),\label{eq:calHA}\\
{\cal H}_{\downarrow}= & \sum_{n}\left(J_{-}c_{n,\downarrow}^{\dagger}c_{n+1,\downarrow}+J_{+}c_{n+1,\downarrow}^{\dagger}c_{n,\downarrow}\right),\label{eq:calHB}
\end{alignat}
where $J_{\pm}=\left(J\pm\sqrt{\gamma^{2}-\Delta^{2}}\right)/2$.
Moreover, $\mathsf{V}$ and $\mathsf{V}^{-1}$ can be applied to the
SHNQC lattice Hamiltonian $H'$, producing the block-diagonalized
Hamiltonian ${\cal H}'$ in Eq.~(\ref{eq:calHp}),
allowing us to directly analyze its spectrum and localization
properties. The block-diagonalization of $H$ and $H'$ by $\mathsf{V}$
and $\mathsf{V}^{-1}$ can be achieved in real space under both PBCs
and OBCs, as long as the integrity of each unit cell is preserved.
The qualitative features of the hopping asymmetry and the associated NHSEs
in $H$ and $H'$ are also not affected by the transformations $\mathsf{V}$
and $\mathsf{V}^{-1}$, as they only act between spin degrees of freedom
and leave the same impact on each unit cell.}

\section{Generalized Brillouin zone\label{subsec:AppB}}

 {After the similarity transformation by ${\cal V}$ and ${\cal V}^{-1}$,
the GBZ of SHN model can be deduced from the GBZ of its subsystem
Hamiltonians $J_{\pm}e^{ik}+J_{\mp}e^{-ik}$. Let $e^{\pm ik}\rightarrow\beta^{\pm1}$
with $\beta\in\mathbb{C}$, we find from the eigenvalue equation $\det[{\cal H}(k)-E]=0$
that 
\begin{equation}
E_{\pm}(e^{ik}\rightarrow\beta)=\pm E(\beta)=J_{\pm}\beta+J_{\mp}\beta^{-1}.\label{eq:Epmbeta}
\end{equation}
Let $E_{\pm}(\beta)=E_{\pm}(\beta e^{i\theta})$, we obtain the GBZ
radii of the upper and lower blocks of ${\cal H}(k)$, i.e., $|\beta_{\pm}|=\sqrt{|J_{\mp}/J_{\pm}|}$
as given in Eq. (\ref{eq:GBZpm}). Since the $|\beta_{+}|$ and $|\beta_{-}|$
are related by $|\beta_{-}|=|\beta_{+}|^{-1}$, we can identify $|\beta_{+}|$
as the GBZ radius $|\beta|$, i.e.,
\begin{equation}
|\beta|=|\beta_{+}|=\sqrt{\left|\frac{J-\sqrt{\gamma^{2}-\Delta^{2}}}{J+\sqrt{\gamma^{2}-\Delta^{2}}}\right|}.\label{eq:GBZ}
\end{equation}
It is clear that when $J\neq0$, we have $|\beta|=1$ ($|\beta|\neq1$)
if $|\gamma|\leq|\Delta|$ ($|\gamma|>|\Delta|$). Therefore, NHSEs
arise only when $|\gamma|>|\Delta|$. In this parameter regime, the
spectrum $E_{\pm}(k)$ of SHN model forms two loops around the origin
$E=0$ on the complex energy plane with opposite circulating directions
vs $k$, implying the $\mathbb{Z}_{2}$ NHSEs under OBCs.}

\section{Symmetrization of the real-space Hamiltonian\label{subsec:AppC}}

The Hamiltonian ${\cal H}'$ in Eq.~(\ref{eq:calHp}) can be further
symmetrized by a similarity transformation, which keeps its spectrum
unchanged. The transformation will nevertheless balance the hopping
terms and remove the NHSEs under OBCs. We consider the transformation
defined as
\begin{equation}
\mathsf{R}=\begin{bmatrix}\sum_{n=1}^{N}\rho_{+}^{n}a_{n}^{\dagger}a_{n} & \mathbb{O}_{N}\\
\mathbb{O}_{N} & \sum_{n=1}^{N}\rho_{-}^{n}b_{n}^{\dagger}b_{n}
\end{bmatrix}.\label{eq:R}
\end{equation}
Applying it to ${\cal H}'$, we find
\begin{equation}
\mathsf{H}'=\mathsf{R}^{-1}{\cal H}'\mathsf{R}=\begin{bmatrix}\mathsf{H}'_{A} & \mathbb{O}_{N}\\
\mathbb{O}_{N} & \mathsf{H}'_{B}
\end{bmatrix},\label{eq:sfHp}
\end{equation}
where
\begin{alignat}{1}
\mathsf{H}'_{A}= & \sum_{n}\left(J_{+}\rho_{+}c_{n,\uparrow}^{\dagger}c_{n+1,\uparrow}+J_{-}\rho_{+}^{-1}c_{n+1,\uparrow}^{\dagger}c_{n,\uparrow}\right)\nonumber \\
+ & \sum_{n}V\cos(2\pi\eta n)c_{n,\uparrow}^{\dagger}c_{n,\uparrow},\label{eq:sfHAp}\\
\mathsf{H}'_{B}= & \sum_{n}\left(J_{-}\rho_{-}c_{n,\downarrow}^{\dagger}c_{n+1,\downarrow}+J_{+}\rho_{-}^{-1}c_{n+1,\downarrow}^{\dagger}c_{n,\downarrow}\right)\nonumber \\
+ & \sum_{n}V\cos(2\pi\eta n)c_{n,\downarrow}^{\dagger}c_{n,\downarrow}.\label{eq:sfHBp}
\end{alignat}
Choosing $\rho_{\pm}$ to make $J_{+}\rho_{+}=J_{-}\rho_{+}^{-1}$
and $J_{-}\rho_{-}=J_{+}\rho_{-}^{-1}$, we find 
\begin{equation}
\rho_{\pm}=\sqrt{J_{\mp}/J_{\pm}}.\label{eq:rhopm}
\end{equation}
Plugging $\rho_{\pm}$ into Eqs.~(\ref{eq:sfHAp}) and (\ref{eq:sfHBp}),
we obtain the symmetrized subsystem Hamiltonians as
\begin{alignat}{1}
\mathsf{H}'_{A}= & \sum_{n}\left(J_{{\rm s}}c_{n,\uparrow}^{\dagger}c_{n+1,\uparrow}+J_{{\rm s}}c_{n+1,\uparrow}^{\dagger}c_{n,\uparrow}\right)\nonumber \\
+ & \sum_{n}V\cos(2\pi\eta n)c_{n,\uparrow}^{\dagger}c_{n,\uparrow},\label{eq:sfHAps}\\
\mathsf{H}'_{B}= & \sum_{n}\left(J_{{\rm s}}c_{n,\downarrow}^{\dagger}c_{n+1,\downarrow}+J_{{\rm s}}c_{n+1,\downarrow}^{\dagger}c_{n,\downarrow}\right)\nonumber \\
+ & \sum_{n}V\cos(2\pi\eta n)c_{n,\downarrow}^{\dagger}c_{n,\downarrow},\label{eq:sfHBps}
\end{alignat}
where $J_{{\rm s}}=\sqrt{J_{+}J_{-}}=\sqrt{J^{2}+\Delta^{2}-\gamma^{2}}/2$.
We see that when $|\gamma|\leq\sqrt{J^{2}+\Delta^{2}}$, the spectrum
of SHNQC is real under OBCs even with hopping asymmetry in its original
representation. When $|\gamma|>\sqrt{J^{2}+\Delta^{2}}$, all hopping
amplitudes of the symmetrized $\mathsf{H}'$ become purely imaginary,
and the PT symmetry of SHNQC is explicitly broken even after the hopping
symmetrization. The spectrum of the system would then have a finite
amount of complex eigenvalues, as numerically verified in the main
text. Notably, as the symmetrized hopping amplitude in this regime
becomes $J_{{\rm s}}=i\sqrt{\gamma^{2}-J^{2}-\Delta^{2}}/2$, the ratio
of complex eigenvalues in the spectrum approaches one when $|V|<2|J_{{\rm s}}|$,
or equivalently at the left side of 
\begin{equation}
|\gamma|=\sqrt{J^{2}+\Delta^{2}+V^{2}}.\label{eq:PB5}
\end{equation}
This spectral phase boundary appears only under OBCs.
For $|\gamma|>\sqrt{J^{2}+\Delta^{2}+V^{2}}$ ($|\gamma|<\sqrt{J^{2}+\Delta^{2}+V^{2}}$),
we expect in Eq.~(\ref{eq:EIratio}) that $|{\rm Im}E|_{{\rm ratio}}\simeq1$
($|{\rm Im}E|_{{\rm ratio}}<1$), as also verified in the main text.

\section{From nonreciprocal chain to Fibonacci ladder\label{subsec:AppD}}
In this Appendix, we explain how the one-sided Fibonacci ladder emerges in the eigenstates along the upper phase boundary, yielding the profile in Fig.~\ref{fig:fibEcho}(b). We first find the macroscopic envelope of the eigenstates and then analyze the nearest-neighbor amplitude ratios. We take $J,\Delta>0$ and $\gamma,V\geq0$ throughout this Appendix.

With $\mathbf{c}_{n}=(c_{n,\uparrow},c_{n,\downarrow})^{\top}$, the Hamiltonian in Eq.~\eqref{eq:Hp} can be written as
\begin{equation}
\begin{split}
H'=&\sum_{n}\Big[\frac{J}{2}\left(\mathbf{c}_{n}^{\dagger}\mathbf{c}_{n+1}+\mathbf{c}_{n+1}^{\dagger}\mathbf{c}_{n}\right)\\
+&\mathbf{c}_{n}^{\dagger}B\mathbf{c}_{n+1}-\mathbf{c}_{n+1}^{\dagger}B\mathbf{c}_{n}\Big]
+\sum_{n}V_{n}\mathbf{c}_{n}^{\dagger}\mathbf{c}_{n},\label{eq:AppD_H}
\end{split}
\end{equation}
where $B=(i\gamma\sigma_{z}+\Delta\sigma_{x})/(2i)$ and $V_{n}=V\cos(2\pi\eta n)$. The single-particle eigenvalue equation reads
\begin{equation}
E\psi_{n}=T_{+}\psi_{n+1}+T_{-}\psi_{n-1}+V_{n}\psi_{n},
\label{eq:AppD_hop}
\end{equation}
where $\psi_n$ is the two-component wave function in the $n$th unit cell and $T_{\pm}=(J/2)\sigma_{0}\pm B$.

\emph{Decoupling of the two sectors.--}Since $\{\sigma_x,\sigma_z\}=0$ and $\sigma_x^2=\sigma_z^2=\sigma_0$, the cross terms in $B^2$ cancel, yielding
$B^2=(\gamma^{2}-\Delta^{2})\sigma_0/4$ and hence
\begin{equation}
\begin{split}
&T_{+}T_{-}=T_{-}T_{+}\\
&=\frac{J^2}{4}\sigma_0-B^2=\frac{J^2+\Delta^2-\gamma^2}{4}\sigma_0
= J_{\rm s}^2\sigma_0.
\end{split}
\label{eq:AppD_prod}
\end{equation}
For $\gamma\neq\Delta$, $T_+$ has two linearly independent right eigenvectors $u_{\pm}$ with distinct eigenvalues $J_{\pm}$, where
\begin{equation}
J_{\pm}=\frac{J\pm\sqrt{\gamma^{2}-\Delta^{2}}}{2},
\qquad
J_{+}J_{-}=J_{\rm s}^{2}.
\label{eq:AppD_Jpm}
\end{equation}
Since $T_-=J\sigma_0-T_+$, we also have $T_-u_\pm=J_\mp u_\pm$. At $\gamma=\Delta$, $B$ becomes a nonzero nilpotent matrix and the two hopping matrices share only one common eigenvector. We treat this case in Appendix~\ref{subsec:AppE} for $J=\Delta=1$.

For $\gamma\neq\Delta$, the linearly independent eigenvectors $u_\pm$ form a basis of the two-dimensional spin space. Expanding $\psi_n=\psi_n^\uparrow u_++\psi_n^\downarrow u_-$ and substituting into Eq.~\eqref{eq:AppD_hop}, we match the coefficients of $u_+$ and $u_-$ to obtain two decoupled chains,
\begin{equation}
\begin{split}
E\psi_{n}^{\uparrow}&=J_{+}\psi_{n+1}^{\uparrow}+J_{-}\psi_{n-1}^{\uparrow}+V_{n}\psi_{n}^{\uparrow},\\
E\psi_{n}^{\downarrow}&=J_{-}\psi_{n+1}^{\downarrow}+J_{+}\psi_{n-1}^{\downarrow}+V_{n}\psi_{n}^{\downarrow},
\end{split}
\label{eq:AppD_chains}
\end{equation}
where the arrows label the two sectors in the transformed basis. The single-particle Hamiltonians of the two sectors are transposes of each other and hence share the same spectrum under both PBCs and OBCs.

\emph{Symmetrization of the hopping amplitudes.--}In the following, we assume $\gamma\neq\Delta$, $J_+J_-\neq0$, and set $\psi_n^\sigma=\rho_\sigma^n\chi_n$ in each sector with
\begin{equation}
\begin{split}
\rho_\uparrow=\rho_+&=J_{\rm s}/J_+,\qquad
\rho_\downarrow=\rho_-=\rho_+^{-1},\\
|\rho_+|&=e^{-\kappa_0},\qquad
\kappa_0=\frac{1}{2}\ln\left|{J_+}/{J_-}\right|.
\end{split}
\label{eq:AppD_gauge}
\end{equation}
Since $J_+\rho_+=J_-/\rho_+=J_{\rm s}$, the eigenvalue equation in either spin sector reduces to
\begin{equation}
E\chi_{n}=J_{\rm s}\left(\chi_{n+1}+\chi_{n-1}\right)+V_{n}\chi_{n}.
\label{eq:AppD_chi}
\end{equation}
Under OBCs, $\chi_0=\chi_{N+1}=0$. Under PBCs, $\psi_{n+N}^\sigma=\psi_n^\sigma$ gives $\chi_{n+N}=\rho_\sigma^{-N}\chi_n$, so on a ring the two sectors generally obey different boundary conditions.
Under OBCs, Eq.~\eqref{eq:AppD_chi} describes a Hermitian AAH chain~\cite{Aubry1980,Harper1955} for $\gamma<\sqrt{J^2+\Delta^2}$: when $\gamma<\Delta$, $\rho_+$ is a pure phase and $\kappa_0=0$, whereas for $\Delta<\gamma<\sqrt{J^2+\Delta^2}$, $\rho_+=e^{-\kappa_0}$ is real and positive. For $\gamma>\sqrt{J^2+\Delta^2}$, choosing the branch $J_{\rm s}=i|J_{\rm s}|$ gives $\rho_+=ie^{-\kappa_0}$. In both regimes with $\gamma>\Delta$, the geometric factors $|\rho_\sigma|^n$ bias the amplitudes of the two sectors toward opposite ends of the open chain. At $\gamma=\sqrt{J^2+\Delta^2}$, $J_-=0$ and the transformation in Eq.~\eqref{eq:AppD_gauge} becomes singular.

\emph{Lyapunov exponent of the symmetrized chain.--}To derive the Lyapunov exponent $\kappa_q$ in Eq.~\eqref{eq:lamqD}, we consider energies in the bulk spectrum of Eq.~\eqref{eq:AppD_chi} for irrational $\eta$ in the thermodynamic limit. For $J_{\rm s}>0$, the Fourier expansion $\chi_n=\sum_m e^{2\pi i\eta nm}\tilde{\chi}_m$ yields the dual equation
\begin{equation}
\frac{V}{2}\left(\tilde{\chi}_{m+1}+\tilde{\chi}_{m-1}\right)+2J_{\rm s}\cos(2\pi\eta m)\tilde{\chi}_{m}=E\tilde{\chi}_{m},
\label{eq:AppD_dual}
\end{equation}
in which $J_{\rm s}$ and $V/2$ exchange their roles. Let $\varepsilon=E/J_{\rm s}$ and $v=V/J_{\rm s}>0$. Dividing Eq.~\eqref{eq:AppD_chi} by $J_{\rm s}$ yields a unit-hopping chain with potential strength $v$ and energy $\varepsilon$, whereas dividing Eq.~\eqref{eq:AppD_dual} by $V/2$ yields one with potential strength $4/v$ and energy $2\varepsilon/v$. Since both equations share the same spectrum, the integrated density of states satisfies $\mathcal{N}_v(\varepsilon)=\mathcal{N}_{4/v}(2\varepsilon/v)$. Applying the Thouless formula \cite{Thouless1972} $\kappa_q(\varepsilon)=\int\ln|\varepsilon-\varepsilon'|\,d\mathcal N_v(\varepsilon')$ and substituting $\varepsilon'=(v/2)\tilde{\varepsilon}'$ with $\int d\mathcal N_{4/v}(\tilde{\varepsilon}')=1$, we find
\begin{equation}
\kappa_{q}(\varepsilon)=\ln(v/2)+\tilde{\kappa}_{q}\left({2\varepsilon}/{v}\right),
\label{eq:AppD_dual2}
\end{equation}
where $\tilde{\kappa}_q$ is the Lyapunov exponent of the dual chain with unit hopping. For $v>2$, the dual potential strength satisfies $4/v<2$, so $\tilde{\kappa}_q$ vanishes on the spectrum~\cite{Aubry1980} and we obtain $\kappa_q=\ln[V/(2J_{\rm s})]$.

For $J_{\rm s}=i|J_{\rm s}|$, multiplying Eq.~\eqref{eq:AppD_chi} by $i$ maps the system onto a chain with real hopping $-|J_{\rm s}|$, onsite potential $iV_n$, and energy $iE$, leaving the wave function $\chi_n$ unchanged. Setting $t=|J_{\rm s}|$, $V_R=0$, and $V_I=V/2$ in Eq.~(6) of Ref.~\cite{CaiJiang2022} yields the same result, $\kappa_q=\ln[V/(2|J_{\rm s}|)]$ for $V>2|J_{\rm s}|$. Along the upper phase boundary $V_c=2J_+$, Eq.~\eqref{eq:critLen} therefore gives $\kappa_q=\kappa_0$ for both real and imaginary $J_{\rm s}$.

\emph{Local variation of the amplitude.--}To resolve the spatial profile within the envelope, we introduce $q_n=-J_{\rm s}\chi_{n+1}/\chi_n$. Whenever $\chi_n\neq0$ and $q_{n-1}\neq0$, Eq.~\eqref{eq:AppD_chi} gives
\begin{equation}
q_{n}=V_{n}-E-{J_{\rm s}^{2}}/{q_{n-1}},
\quad
\left|{\chi_{n}}/{\chi_{n+1}}\right|={|J_{\rm s}|}/{|q_{n}|}.
\label{eq:AppD_riccati}
\end{equation}
With $J^\uparrow=J_+$ and $J^\downarrow=J_-$, we have $J_{\rm s}/\rho_\sigma=J^\sigma$. Substituting $\psi_n^\sigma=\rho_\sigma^n\chi_n$, we obtain
\begin{equation}
{|\psi_{n}^{\sigma}|}/{|\psi_{n+1}^{\sigma}|}
={|\chi_{n}|}/{|\rho_{\sigma}\chi_{n+1}|}
={|J^{\sigma}|}/{|q_{n}|}.
\label{eq:AppD_gain}
\end{equation}
The amplitude at $n$ exceeds that at $n+1$ when $|q_n|<|J^\sigma|$. Comparing the amplitudes on both sides of $n$, we find that the density has a strict local maximum at $n$ if and only if $|q_n|<|J^\sigma|<|q_{n-1}|$.

\emph{Resonance condition.--}When $V_n$ is close to $E$, the amplitude ratio in Eq.~\eqref{eq:AppD_gain} can become large. In the regime $|V_n-E|\gg|J_{\rm s}^2/q_{n-1}|$, we have
\begin{equation}
|q_{n}|\simeq|V_{n}-E|,\quad
{|\psi_{n}^{\sigma}|}/{|\psi_{n+1}^{\sigma}|}\simeq{|J^{\sigma}|}/{|V_{n}-E|}.
\label{eq:AppD_res}
\end{equation}
When the two terms in Eq.~\eqref{eq:AppD_riccati} are comparable, both must be retained. In particular, at exact resonance $V_n=E$ with finite nonzero $q_{n-1}$, we have $q_n=-J_{\rm s}^2/q_{n-1}$, so that $|\psi_n^\sigma/\psi_{n+1}^\sigma|=|q_{n-1}|/|J^{-\sigma}|$. The amplitude ratio is thus determined by $q_{n-1}$ from the preceding site.

\emph{Fibonacci distances.--}Let $n_0$ be the position of the dominant peak of the density in Fig.~\ref{fig:fibEcho}(b) and $d=n_0-n$ the distance to its left. For $\eta=(\sqrt{5}-1)/2$ and the Fibonacci numbers $F_1=F_2=1$, $F_{k+1}=F_k+F_{k-1}$, the potential satisfies
\begin{equation}
V_{n-F_{k}}-V_{n}=2V\sin(\pi\eta F_{k})\sin(2\pi\eta n-\pi\eta F_{k}).
\label{eq:AppD_ret}
\end{equation}
Since $|F_k\eta-F_{k-1}|=\eta^k$ for $k\geq2$, we find
\begin{equation}
|V_{n-F_k}-V_n|\leq 2V|\sin(\pi\eta F_k)|\leq 2\pi V\eta^k.
\label{eq:AppD_bound}
\end{equation}
At $V=V_c\simeq1.9798$, the upper bound $2\pi V\eta^k$ gives about $0.26$, $0.1$, and $0.04$ for $F_k=21$, $55$, and $144$, respectively. As $F_{k+1}/F_k\to\eta^{-1}$, the spacing of successive Fibonacci distances on the $\ln d$ axis approaches $\ln\eta^{-1}$.

Whereas Eq.~\eqref{eq:AppD_bound} bounds the potential difference between two sites, the resonance condition in Eq.~\eqref{eq:AppD_res} depends on $|V_n-E|$. By the triangle inequality,
\begin{equation}
|V_{n_0-F_k}-E|\leq |V_{n_0}-E|+2\pi V\eta^k.
\label{eq:AppD_detuning}
\end{equation}
For the state in Fig.~\ref{fig:fibEcho}, $|V_{n_0}-E|\simeq0.103$. Among the six marked distances, $V_{n_0-d}$ is closest to $V_{n_0}$ at $d=144$ and closest to $E$ at $d=55$. At $d=55$ (i.e., $n=n_0-55$), we have $|V_n-E|\simeq0.0078$ and $|J_{\rm s}^2/q_{n-1}|\simeq0.0042$. Retaining both terms in Eq.~\eqref{eq:AppD_riccati} yields $|q_n|\simeq0.012<J_+\simeq0.99<|q_{n-1}|\simeq2.36$, in agreement with the local maximum in Fig.~\ref{fig:fibEcho}(b).

\emph{Spatial profile of the eigenstate.--}Multiplying the ratios in Eq.~\eqref{eq:AppD_gain} from $n$ to $n_0-1$ for $n<n_0$, we obtain
\begin{equation}
\ln\left|\psi_{n}^{\sigma}\right|=\ln\left|\psi_{n_{0}}^{\sigma}\right|
+\sum_{m=n}^{n_{0}-1}\ln{|J^{\sigma}/q_m|}.
\label{eq:AppD_tel}
\end{equation}
The height of a secondary peak thus depends on all intermediate amplitude ratios $|J^\sigma|/|q_m|$. For the $\uparrow$ sector under OBCs, the exponential decay rate to the left of the localization center $n_0$ of $\chi_n$ is $\kappa_+=\kappa_q-\kappa_0$ [Eq.~\eqref{eq:lyap}]. At $V=V_c$, this rate vanishes and the envelope forms a plateau, while finite-interval fluctuations of the sum in Eq.~\eqref{eq:AppD_tel} produce the secondary peaks. For $V>V_c$, the envelope decays at rate $\kappa_+=\ln(V/V_c)$, suppressing distant peaks.
Under PBCs, the same local recursion applies together with the boundary condition given below Eq.~\eqref{eq:AppD_chi}. As shown in Figs.~\ref{fig:fibEcho}(c) and \ref{fig:fibEcho}(d), both $V_n-E$ and the logarithmic amplitude exhibit nearly identical profiles around $n_0$, $n_0-55$, and $n_0-144$. The approximate repetition of the potential thus favors secondary maxima at Fibonacci distances, although their actual occurrence also depends on $q_{n-1}$ through Eq.~\eqref{eq:AppD_riccati}. In the Hermitian AAH chain, the potential shares the same property, but the directional envelope $|\rho_\sigma|^n$ is absent.

\section{Upper-triangular pumping on the horizontal phase boundary\label{subsec:AppE}}
In this Appendix, we explain why the weights $w_-(m)$ in Fig.~\ref{fig:wminus} differ markedly between PBCs and OBCs. We consider the phase boundary $\gamma=\Delta=1$ with $J=1$, where the spin rotation $W_{\rm spin}$ in Sec.~\ref{subsec:crit} defines $c_{n,\pm}=(c_{n,\uparrow}\pm i c_{n,\downarrow})/\sqrt{2}$. The $+$ and $-$ sectors correspond to the upper and lower diagonal blocks of $H_{\rm blk}$ in Eq.~\eqref{eq:Hhoriz}, with the $+$ orbital in each unit cell spanning the null space of $B$. The off-diagonal block $H_{+-}$ couples the $-$ and $+$ sectors according to $(H_{+-}\phi)_n=\phi_{n+1}-\phi_{n-1}$. We refer to this one-way coupling as upper-triangular pumping.

Let $\{|\phi_m\rangle\}_{m=1}^N$ be a real eigenbasis of $H_{\rm AAH}$ with eigenvalues $E_m$. For a nondegenerate $E_m$, one right eigenstate of $H_{\rm blk}$ is $|\Psi_m^{(1)}\rangle=(|\phi_m\rangle,0)^T$. We write a second right eigenstate at the same energy as $(|x_m\rangle,|\phi_m\rangle)^T$ before normalization, for which Eq.~\eqref{eq:Hhoriz} gives
\begin{equation}
(E_m-H_{\rm AAH})|x_m\rangle=H_{+-}|\phi_m\rangle.
\label{eq:AppE_x}
\end{equation}
Since $H_{+-}$ is real and antisymmetric, $\langle\phi_m|H_{+-}|\phi_m\rangle=0$, so $H_{+-}|\phi_m\rangle$ is orthogonal to the null space $\mathrm{span}\{|\phi_m\rangle\}$ of the Hermitian operator $E_m-H_{\rm AAH}$. Eq.~\eqref{eq:AppE_x} therefore admits a solution. Because adding any multiple of $|\phi_m\rangle$ leaves Eq.~\eqref{eq:AppE_x} unchanged, we fix $|x_m\rangle$ uniquely by imposing $\langle\phi_m|x_m\rangle=0$. Expanding $|x_m\rangle$ in the eigenbasis of $H_{\rm AAH}$, we find the normalized partner eigenstate
\begin{gather}
|\Psi_{m}^{(2)}\rangle=\frac{1}{\sqrt{1+g_{m}^{2}}}
\begin{pmatrix}
\sum_{r\neq m}\dfrac{\langle\phi_{r}|H_{+-}|\phi_{m}\rangle}{E_{m}-E_{r}}|\phi_{r}\rangle \\[6pt]
|\phi_{m}\rangle
\end{pmatrix},
\label{eq:AppE_partner}\\
g_{m}^{2}=\sum_{r\neq m}\left|\frac{\langle\phi_{r}|H_{+-}|\phi_{m}\rangle}{E_{m}-E_{r}}\right|^{2}.
\label{eq:AppE_g2}
\end{gather}
$g_m^2=\langle x_m|x_m\rangle$ is the squared norm of $|x_m\rangle$. The residual weight $w_-(m)$ plotted in Fig.~\ref{fig:wminus} is the squared norm of the $-$ component of $|\Psi_m^{(2)}\rangle$, which follows from Eq.~\eqref{eq:AppE_partner} as $w_-(m)=(1+g_m^2)^{-1}$.

\begin{figure}[!tbp]
\centering
\includegraphics[width=0.9\columnwidth]{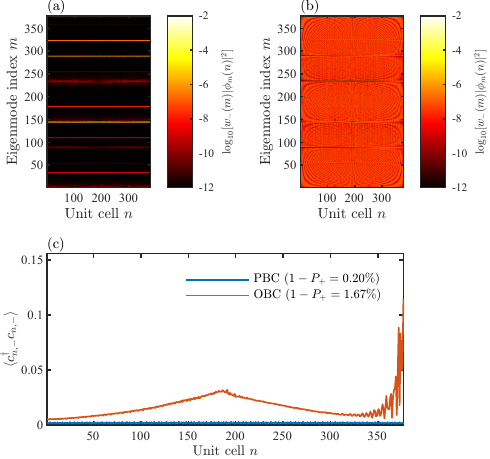}
\caption{Density in the $-$ sector on the horizontal phase boundary for $N=377$, $J=\gamma=\Delta=1$, and $V=0.4$. (a) and (b) give the $-$ sector density $\log_{10}[w_-(m)|\phi_m(n)|^2]$ of the partner eigenstates in Fig.~\ref{fig:wminus} under PBCs and OBCs with $\phi_m(n)=\langle n|\phi_m\rangle$. (c) Time-averaged density $\overline{\langle c_{n,-}^\dagger c_{n,-}\rangle}$. For PBCs, we take $\sigma=\downarrow$ in Eq.~\eqref{eq:Psi0} and average over $100$ times in $(9\times10^4,10^5]$. For OBCs, we take $\sigma=\uparrow$ and average over $800$ times in $[10^6,10^7]$.}
\label{fig:horizMech}
\end{figure}

The case $V=0$ under PBCs requires separate consideration. In momentum space, $H_{+-}(k)=2i\sin k$ couples the two sectors at the same $k$. Whenever $\sin k\neq0$, the corresponding $2\times2$ block of $H_{\rm blk}$ is equivalent to a Jordan block up to a rescaling of the basis vectors and therefore possesses only one independent right eigenvector, which lies in the $+$ sector. For odd $N$ (as used in our numerics), only the $k=0$ block retains two independent eigenvectors, one of which can be chosen to lie entirely in the $-$ sector. Because the $\pm k$ levels of $H_{\rm AAH}$ are degenerate at $V=0$, Eqs.~\eqref{eq:AppE_partner} and \eqref{eq:AppE_g2} do not apply there.

Under PBCs at finite $V$, the levels originating from a $\pm k$ doublet can remain closely spaced in energy. When their spacing is small compared with the matrix element of $H_{+-}$, Eq.~\eqref{eq:AppE_g2} gives $g_m\gg1$ and $w_-(m)\ll1$. Across $V=0.2$, $0.4$, $0.6$, and $0.8$, the typical weights are of order $10^{-11}$--$10^{-8}$, with at most $23$ out of $377$ partner eigenstates exceeding the reference value $w_-=10^{-5}$ (dashed line in Fig.~\ref{fig:wminus}). At the triple point $V=1$, this count rises to $347$ out of $377$.

Under OBCs, $g_m^2$ can be expressed directly in terms of the spatial spread of $|\phi_m\rangle$. Introducing the position operator $X=\sum_{n=1}^{N}n|n\rangle\langle n|$, we have $H_{+-}=2[H_{\rm AAH},X]$ for $J=1$, and hence $\langle\phi_r|H_{+-}|\phi_m\rangle=2(E_r-E_m)\langle\phi_r|X|\phi_m\rangle$. The energy denominator cancels in Eq.~\eqref{eq:AppE_g2}, yielding
\begin{equation}
g_m^2=4\big(\langle X^2\rangle_m-\langle X\rangle_m^2\big),
\label{eq:AppE_var}
\end{equation}
where $\langle\cdots\rangle_m$ denotes the expectation value in $|\phi_m\rangle$. Since $1\le X\le N$, the variance is bounded by $(N-1)^2/4$, so Eq.~\eqref{eq:AppE_var} enforces $g_m^2\le(N-1)^2$ and prevents $w_-(m)=(1+g_m^2)^{-1}$ from collapsing regardless of the level spacing (for $N=377$, this gives the strict lower bound $w_-(m)\gtrsim 7\times10^{-6}$, and $\sim 2\times10^{-5}$ for an extended state with variance $\sim N^2/12$). Under PBCs, the closing bond between the first and last unit cells contributes an extra term to $[H_{\rm AAH},X]$, so the commutator identity breaks down and Eq.~\eqref{eq:AppE_var} no longer holds. At $V=0.4$, all $377$ partner eigenstates under OBCs satisfy $w_-(m)\gtrsim1.7\times10^{-5}$, as shown in Fig.~\ref{fig:wminus}, and Figs.~\ref{fig:horizMech}(a) and \ref{fig:horizMech}(b) show the real-space distributions of these weights.

Figure~\ref{fig:horizMech}(c) shows the density remaining in the $-$ sector after time evolution. For the initial states and averaging intervals specified in the caption, this density is larger in the bulk under OBCs and is enhanced near the right edge. We refer to the mean number of fermions remaining in the $-$ sector as the unpumped population $N(1-P_+)$, with $P_+$ defined in Sec.~\ref{subsec:crit}. These unpumped states govern the entanglement across the cut.

\bibliography{reference_fixed6}

\end{document}